\documentclass[
reprint,
amsmath,amssymb,
aps,
prx,
longbibliography,
superscriptaddress,
]{revtex4-2}

\usepackage{graphicx}
\usepackage{dcolumn}
\usepackage{bm}
\usepackage{bbold}
\usepackage{hyperref}
\usepackage{amsmath}
\usepackage{amsthm}
\newtheorem{theorem}{Theorem}
\usepackage{braket}
\usepackage{color}
\makeatletter

\newcommand{\Var}{\text{Var}}

\newcommand{\dd}{\text{d}}

\newcommand{\abs}[1]{|#1|}
\DeclareMathOperator{\sinc}{sinc}

\begin{document}

\preprint{APS/123-QED}

\title{Universal Theoretical Framework for Quantum Many-body Metrology: Entanglement, Non-linearity, Criticality and Dynamics}


\author{Wenkui Ding}
\email{wenkuiding@zstu.edu.cn}
\affiliation{Zhejiang Key Laboratory of Quantum State Control and Optical Field Manipulation, Department of Physics, Zhejiang Sci-Tech University, 310018 Zhejiang, China}
\affiliation{Graduate School of China Academy of Engineering Physics, Beijing 100193, China}

\begin{abstract}

We establish a unified theoretical framework for quantum-enhanced metrology in many-body systems. By analyzing dynamic sensing schemes governed by parameter-dependent Hamiltonians, we unveil fundamental connections across diverse protocols that exploit distinct quantum resources. Through a set of rigorous inequalities, we link general dynamic sensing to two-step Ramsey interferometry, wherein a nonlinear Hamiltonian prepares the entangled probe state. We further demonstrate an underlying connection between sudden-quench sensing and ground-state overlap schemes. Crucially, we prove a no-go theorem establishing the precise conditions under which nonlinear Hamiltonians can yield quantum-enhanced sensitivity in dynamic protocols. Finally, by applying our theory to systems exhibiting quantum phase transitions, we revisit criticality-based metrology and systematically clarify the role of criticality in achieving a quantum advantage.

\end{abstract}

\date{\today}
\maketitle


\section{Introduction}

Quantum metrology~\cite{giovannetti2006quantum,giovannetti2011advances} stands at the forefront of quantum science and technology, promising unprecedented precision in parameter estimation. By exploiting quantum resources, quantum sensors can systematically suppress noise to achieve measurement sensitivities that surpass the standard quantum limit (SQL)~\cite{degen2017quantum,barry2020sensitivity}. Traditionally, this quantum advantage relies on the preparation of highly entangled or squeezed quantum states~\cite{wineland1992spin,huang2024entanglement}. When utilized as inputs for interferometers—such as Mach-Zehnder setups or the LIGO detectors—these nonclassical states elevate precision beyond the SQL, potentially approaching the fundamental Heisenberg limit. However, generating and maintaining these macroscopic, highly entangled probe states is notoriously fragile and experimentally demanding. Consequently, alternative paradigms for quantum-enhanced sensing have recently attracted considerable attention~\cite{braun2018quantum}. In particular, many-body quantum metrology offers a powerful route to surpass the SQL by harnessing intrinsic system features—such as quantum criticality, nonlinear interactions, and nonequilibrium dynamics—thereby circumventing the need to prepare delicate entangled states beforehand~\cite{montenegro2025quantum}.

Quantum parameter estimation theory evaluates the precision that the quantum metrology and sensing schemes can achieve~\cite{toth2014quantum}.
Basically, for the quantum parameter estimation, we estimate the parameter $\lambda$ by measuring the parameter dependent quantum state $\rho_\lambda$.
The quantum Cramer-Rao bound~\cite{braunstein1994statistical} gives the lower bound on the estimation uncertainty, $\delta\lambda\geq 1/\sqrt{\nu F_\lambda}$, where $\nu$ is the repetition number of measurements and $F_\lambda$ represents the quantum Fisher information (QFI).
By defining the symmetric logarithmic derivative $L$, the QFI can be calculated as $F_\lambda=\text{Tr}[\rho_\lambda L^2]$, where $L$ satisfies the equation that $\frac{\partial\rho_\lambda}{\partial\lambda}=\frac{1}{2}(\rho_\lambda L+L\rho_\lambda)$.
Specifically, we consider the parameter encoding process governed by a unitary time evolution $U_\lambda(t)$, with the initial probe state $\rho_0$~\cite{liu2015quantum}.
When the probe state can be spectral decomposed as $\rho_0=\sum_{i=1}^M p_i|\phi_i\rangle\langle\phi_i|$, the QFI to estimate $\lambda$ can be calculated as,
\begin{equation}
    F_\lambda = 4\sum_{i=1}^M p_i\langle\Delta^2 h_\lambda\rangle_i - \sum_{i\neq j}\frac{8p_ip_j}{p_i+p_j}|\langle\phi_i|h_\lambda|\phi_j\rangle|^2.
\end{equation}
where $\langle\Delta^2 h_\lambda\rangle_i\equiv\text{Var}_{|\phi_i\rangle}[h_\lambda]= \langle\phi_i| h_\lambda^2 |\phi_i\rangle - (\langle\phi_i| h_\lambda |\phi_i\rangle)^2$.
Here, the transformed local generator is defined as $h_\lambda\equiv iU_\lambda^\dagger(t)\frac{\partial}{\partial\lambda}U_\lambda(t)$.
Specifically, when the unitary parameter encoding process $U_\lambda(t)$ governed by the time- and parameter-dependent Hamiltonian $H_\lambda(t)$, namely $i\frac{\partial U_\lambda(t)}{\partial t}=H_\lambda(t)U_\lambda (t)$, the transformed local generator can de represented in the integral form as $h_\lambda=\int_0^tU^\dagger_\lambda(s)\frac{\partial H_\lambda(s)}{\partial\lambda}U_\lambda(s)ds$.
Particularly, when the initial state is a pure state $\rho_0=|\Psi_0\rangle\langle\Psi_0|$, the QFI is simply the variance of the transformed local generator $F_\lambda=4\text{Var}_{|\Psi_0\rangle}[h_\lambda]$.
In this study, we will focus on the optimal sensitivity or the maximal QFI, which is always attained by a pure probe state due to the convexity of the QFI.
Thus, from now on, we always assume the probe state to be a pure state $|\Psi_0\rangle$.


Interferometry, like Mach-Zehnder or Ramsey, is the well-developed method for quantum metrology~\cite{yurke1986su2}.
Typically, they utilize linear Hamiltonians to encode the parameter and harness quantum entangled states, such as GHZ state or spin squeezed state, to achieve the quantum-enhanced sensitivity~\cite{pezze2018quantum}.
However, entangled states are extremely fragile, being prone to decoherence and environmental noise~\cite{demkowicz2012elusive,escher2011general}.
Specifically, the central limit theorem indicates that the estimation uncertainty of the quantum sensor will be reduced when the number of constitutes (particles or qubits) increases.
Meanwhile, it usually makes restrictions on the volume of the quantum sensors.
As the number of constitutes increases, the density of the constitutes increases as well.
This will result in the increase of the coupling strength between constitutes, leading to the decay of the quantum entangled state into the mixed state, and the quantum enhancement will be diminished.
Consequently, this trade-off makes the quantum-enhanced sensitivity only observed in relatively small particle numbers~\cite{bohnet2016quantum,luo2017deterministic}, and it becomes the main obstacle to maintain the quantum enhancement with a large particle density.

On one hand, the interaction between particles in quantum many-body systems will result in decoherence of the quantum state, leading to the reduction of the overall sensitivity of the interferometry based sensing schemes.
On the other hand, many recent studies have proposed various sensing schemes to utilize the interactions in the quantum many-body system to realize quantum-enhanced sensing without entanglement~\cite{braun2018quantum}.
Two representative directions are the criticality-based metrology and the non-linear metrology.
Typically, in quantum many-body systems, the simultaneous presence of the interacting term and the linear term can result in quantum phase transition.
The criticality-based metrology exploits the high susceptibility to the driving parameter near the phase transition point.
Meanwhile, the non-linear metrology directly employs the non-linear interacting term as the parameter encoding Hamiltonian, while regarding the coupling strength as the parameter to be estimated.

Specifically, for non-linear metrology, the interacting Hamiltonian is straightforwardly applied to encode the parameter~\cite{roy2008exponentially,li2019sensitivity,boixo2007generalized,hall2012does,beau2017nonlinear}.
Namely, the parameter encoding is governed by the unitary evolution $U_\mu=e^{-i \mu H_0 t}$, with $H_0$ being the non-linear interacting Hamiltonian, such as $H_0=(\sum_{i=1}^N\sigma_i^z)^2$.
For some non-linear metrology schemes, the QFI scales as $F_\mu\propto t^2N^\alpha$, with $\alpha>1$, when the probe state is restricted to be separable states~\cite{boixo2008quantum,sewell2014ultrasensitive}.
As a comparison, this corresponds to surpassing the standard quantum limit for linear interferometry, which requires entangled probe states.
Furthermore, for some non-linear metrology schemes, the QFI can exhibit scaling beyond the Heisenberg scaling for linear interferometry~\cite{roy2008exponentially,napolitano2011interaction}.
As a result, quantum non-linear metrology is proposed as a method to realize quantum-enhanced sensing without entanglement or to achieve super-Heisenberg scaling sensitivity~\cite{braun2018quantum}.

In fact, we can add the non-linear terms to the linear interferometry to assist the quantum metrology scheme, and this is often called 'Hamiltonian extension'~\cite{fraisse2017hamiltonian} or the dynamic sensing scheme.
For instance, the parameter encoding Hamiltonian can be represented as $H_\lambda=H_0+\lambda H_1$, where $H_0$ represents non-linear terms and $H_1$ contains only linear terms.
Although it has been proved that, for the specific parameter encoding $U_\lambda=e^{-iH_\lambda t}$, the QFI satisfies $F_\lambda\leq t^2||H_1||^2$, where the seminorm $||\cdot||$ corresponds to the difference between the maximal eigenvalue and the minimal eigenvalue.
Namely, the upper bound of the QFI corresponds to the Heisenberg limit of the linear interferometry (without $H_0$).
Thus, the addition of non-linear terms cannot make the ultimate sensitivity surpassing the Heisenberg limit~\cite{de2013quantum}.
However, the advantage of the dynamic sensing scheme is that the Heisenberg scaling can be achieved with the initial state only needs to be separable states.
Thus, the dynamic sensing scheme is also a protocol to realized quantum-enhanced sensing without entanglement~\cite{ding2022dynamic}.

Meanwhile, the Hamiltonian of quantum many-body systems typically consists of non-linear terms and linear terms at the same time.
The competing mechanism between non-linear terms and linear terms can lead to quantum phase transitions.
When the quantum many-body system exhibits quantum phase transition, a slight change of the driving parameter near the phase transition point will result in a significant change in the observables of the system.
This feature motivates the development of the criticality-based metrology schemes~\cite{garbe2020critical,hotter2024combining,mihailescu2026critical}, which are recently being implemented experimentally as well~\cite{liu2021experimental,ding2022enhanced,beaulieu2025criticality}.
Although advanced techniques are being developed for the criticality-based metrology~\cite{ilias2022criticality,salvia2023critical,alushi2024optimality}, there are basically two ways to implement the criticality enhanced metrology, namely the equilibrium method and the non-equilibrium method.
Ground state overlapping is the most popular method to implement the equilibrium sensing scheme.
When approaching the critical point at the thermodynamic limit, the energy gap vanishes and the static QFI (equals to four times of the fidelity susceptibility) may exhibit divergence behaviour.
Alternatively, for finite-size quantum systems, the QFI may exhibit super-extensive scaling with respect to the system size $N$ when approaching the critical point.
However, the equilibrium sensing scheme does not include an explicit time dependence.
Particularly, when approaching the critical point, to maintain the quantum state in the ground state, the time needed for the adiabatic evolution also diverges, leading to the so-called 'critical slowing down' problem.
In fact, after appropriately taking into account the time needed for the adiabatic evolution, the quantum enhancement in the overall sensitivity will be diminished~\cite{rams2018at}.
On the contrary, the non-equilibrium method to implement the criticality-based metrology encodes the parameter via the dynamic evolution, which possesses an explicit time dependence.
One implementation of the non-equilibrium sensing scheme can be regarded as a specific case of the general dynamic sensing scheme, with the parameter encoding Hamiltonian $H(\lambda)$ prepared near the critical point $\lambda=\lambda_c$.
It has been argued that the dynamic sensing scheme can exhibit critical enhancement as well~\cite{chu2021dynamic}.

In this article, we establish a universal theoretical framework to unify these various quantum many-body sensing schemes.
The bridge to connect these schemes is the dynamic sensing scheme with a unitary parameter encoding process governed by a general parameter-dependent quantum many-body Hamiltonian.
By deriving several fundamental inequalities for the dynamic QFI, we reveal the underlying connections among these various quantum many-body sensing schemes.
This will help us understand the origin of the sensitivity enhancement in the quantum many-body metrology.
Particularly, this universal theory framework will clarify the role played by non-linearity, entanglement or criticality, in the genuine overall sensitivity enhancement.

The content of the article is organized as follows.
In Sec. II, we review quantum metrology in quantum many-body systems, including interferometry, non-linear metrology, dynamic sensing and criticality-based metrology.
In Sec. III, by comprehensively investigating the general dynamic sensing scheme, we reveal the underlying relations between these various quantum many-body sensing schemes via deriving multiple fundamental inequalities for the QFI.
In Sec. IV, we revisit the criticality-based metrology using the established universal theoretical framework, clarifying the role that criticality played in the quantum enhancement.
In Sec. V, we propose the generalized sudden quench scheme, where the quantum enhancement from the criticality emerges.
Finally, in the last section, we make conclusions and discussions.

\section{Reviews on quantum many-body metrology}
\begin{table*}
\caption{\label{tab:table10}Mathematical description of quantum many-body metrology schemes. We assume $H_0$ to be the non-linear Hamiltonian and $H_1$ to be the linear Hamiltonian, while $H(\lambda)=H_0+\lambda H_1$.}
\begin{ruledtabular}
\begin{tabular}{cc}
Metrology method&Mathematical description\\ \hline
linear interferometry with entangled state&$|\psi(\lambda,t_1+t_2)\rangle=e^{-i\lambda H_1 t_2}e^{-iH_0t_1}|\psi_\text{sep}\rangle$\\ 
non-linear metrology~\cite{boixo2007generalized}&$|\psi(\mu,t)\rangle=e^{-i\mu H_0 t}|\psi_\text{sep}\rangle$\\
 general dynamic sensing scheme~\cite{pang2014quantum,fraisse2017enhancing}&$|\psi(\lambda,t)\rangle=e^{-i(H_0+\lambda H_1)t}|\psi_\text{sep}\rangle$ \\ \hline
 ground state overlapping&$H(\lambda)|\psi_n(\lambda)\rangle=E_n(\lambda)|\psi_n(\lambda)\rangle$, $|\psi_n(\lambda_c)\rangle\xrightarrow{\text{adiabatic}}|\psi_n(\lambda_c+\delta\lambda)\rangle$\\
sudden quench scheme~\cite{rams2018at}&$H(\lambda_c)|\psi_n(\lambda_c)\rangle=E_n(\lambda_c)|\psi_n(\lambda_c)\rangle$, $|\psi(\lambda,t)\rangle=e^{-iH(\lambda_c+\delta\lambda)t}|\psi_0(\lambda_c)\rangle$\\
criticality-based dynamic sensing~\cite{chu2021dynamic}&$|\psi(\lambda_c+\delta\lambda,t)\rangle=e^{-i[H_0+(\lambda_c+\delta\lambda) H_1]t}|\psi_\text{sep}\rangle$\\
Ramsey-like critical metrology~\cite{frerot2018quantum}&$H(\lambda_c)|\psi_n(\lambda_c)\rangle=E_n|\psi_n(\lambda_c)\rangle$, $|\psi(\lambda,t)\rangle=e^{-i\lambda H_1t}|\psi_0(\lambda_c)\rangle$\\
\end{tabular}
\end{ruledtabular}
\end{table*}

\subsection{Liner interferometry using entangled state as probe state\label{sec:two_step_ramsey}}
For the unitary parameter encoding $U_\lambda=e^{-iH_\lambda t}$ governed by the Hamiltonian that $H_\lambda=\lambda H_1$, where the parameter to be estimated $\lambda$ is a multiplier, the corresponding QFI is $F_\lambda=4t^2\text{Var}_{|\Psi_0\rangle}[H_1]$, with $|\Psi_0\rangle$ being the pure probe state.
When $H_1$ only contains non-interacting terms, such as $H_1=\sum_{i=1}^N\mathbf{n}_i\cdot \mathbf{\sigma}_i$, it corresponds to the linear interferometry.
For the linear interferometry, when the initial probe state $|\Psi_0\rangle$ is restricted to be separable states, the maximal QFI scales as the standard quantum limit, $F_\lambda \propto Nt^2$.
To surpass the standard quantum limit or even achieving the Heisenberg limit, $F_\lambda\propto N^2t^2$, the initial probe state needs to be entangled.


Meanwhile, the entangled state is usually prepared from separable states using non-linear Hamiltonians.
For instance, we can prepare the Greenberger-Horne-Zeilinger (GHZ) state using the one-axis-twisting Hamiltonian $H_0 = (\sum_{i=1}^N\sigma_i^z)^2$ from a fully separable transverse state $\vert{}\Psi_0\rangle = \vert{}+x\rangle^{\otimes N} = \left( \frac{\vert{}0\rangle + \vert{}1\rangle}{\sqrt{2}} \right)^{\otimes N}$.
Specifically, for even $N$, the resulting evolved state, $\vert{}\Psi_p\rangle =e^{-i t_{\rm GHZ} H_0}\vert{}\Psi_0\rangle= \frac{1}{\sqrt{2}} \left( e^{-i\pi/4} \vert{}+x\rangle^{\otimes N} + e^{i\pi/4} \vert{}-x\rangle^{\otimes N} \right)$, is a GHZ state in the $x$-basis, where the evolution time $t_{\rm GHZ} = \pi/8$.
Then, for the linear interferometry, the parameter is encoded to the prepared probe state via $U_\lambda=e^{-i\lambda H_1 t}$, with the linear Hamiltonian $H_1=\sum_{i=1}^N\sigma_i^x$.
Thus, the QFI to estimate $\lambda$ is $F_\lambda=4t^2\text{Var}_{|\Psi_p\rangle}(H_1)=4N^2t^2$, indicating the Heisenberg scaling.

Therefore, for the Ramsey-like interferometric sensing scheme, we first apply the non-linear Hamiltonian $H_0$ on the separable state to prepare the entangled or squeezed state, $|\Psi(t_1)\rangle=e^{-iH_0t_1}|\Psi_{\rm sep}\rangle$.
Then, the prepared entangled or squeezed state is used as the input probe state for the linear interferometer, and the parameter is encoded into the quantum state as $|\Psi(t_1+t_2)\rangle=e^{-i\lambda H_1 t_2}|\Psi(t_1)\rangle$.
To summarize, for this two-step Ramsey sensing scheme, we have the overall parameter-dependent state as $|\Psi_\lambda(t_1+t_2)\rangle=e^{-i\lambda H_1 t_2}e^{-iH_0 t_1}|\Psi_{\rm sep}\rangle$, with $|\Psi_{\rm sep}\rangle$ being an separable state, then the corresponding QFI to estimate $\lambda$ is 
\begin{equation}
\label{eq:qfi_two_step_ramsey}
F_\lambda=4t_2^2\text{Var}_{|\Psi_{\rm sep}\rangle}[e^{iH_0t_1}H_1e^{-iH_0t_1}].
\end{equation}
In quantum metrology, we are particularly interested in the scaling behaviour of the QFI with respect to the system size.
To be specific, by optimizing over the evolution time $t_1$ and the initial separable state $|\Psi_{\rm sep}\rangle$, if $\max_{t_1,|\Psi_{\rm sep}\rangle}\left\{\text{Var}_{|\Psi_{\rm sep}\rangle}[e^{iH_0t_1}H_1e^{-iH_0t_1}]\right\}\propto N^\alpha$, with $\alpha>1$, then we can say that $H_0$ can be used to prepare the entangled state which can provide metrological gain to the linear interferometry.

\subsection{Non-linear metrology}
For non-linear metrology, the Hamiltonian governing the parameter encoding is $H_\mu=\mu H_0$, where $H_0$ contains interacting or non-linear terms, such as $H_0 = (\sum_{i=1^N}\sigma_i^z)^2$.
Here, $\mu$ is the parameter to be estimated, and it usually represents the coupling strength.
Again, since $\mu$ is a multiplier, when the initial probe state is the pure state $|\Psi_0\rangle$, the corresponding QFI is 
\begin{equation}
F_\mu=4t^2 \text{Var}_{|\Psi_0\rangle}[H_0].
\end{equation}
Compared to linear interferometry, the advantage of non-linear metrology lies in two aspects.
First, the QFI to estimate $\mu$ can exhibit a scaling with $N$ that surpasses the conventional Heisenberg limit for linear interferometry, namely $F_\lambda\propto N^\alpha t^2$, with $\alpha>2$.
This indicates that the non-linear metrology can achieve the so-called super-Heisenberg scaling~\cite{roy2008exponentially,boixo2007generalized}.
Second, when the initial probe state is restricted to be the separable state, the non-linear metrology can exhibit a scaling that surpasses the conventional standard quantum limit for linear interferometry, namely $F_\lambda\propto N^\alpha t^2$, with $\alpha>1$.
Due to this reason, the non-linear metrology is proposed as a means to realize quantum-enhanced metrology without entanglement~\cite{braun2018quantum}.

To illustrate the non-linear metrology, we consider several examples.
First, we consider applying the one-axis-twisting Hamiltonian $H_0 = (\sum_{i=1}^N\sigma_i^z)^2$.
It has been proved that~\cite{imai2025metrological} the maximal QFI to estimate $\mu$ after optimized over all possible separable states scales as $\max_{|\Psi_{\rm sep}\rangle}\{F_\mu\}=4t^2\max_{|\Psi_{\rm sep}\rangle}\{\text{Var}_{|\Psi_{\rm sep}\rangle}[H_0]\}\propto N^3 t^2$.
This indicates that the sensitivity of this non-linear sensing scheme with separable probe states, surpasses the Heisenberg scaling for linear interferometry.
Thus, quantum non-linear metrology using non-linear twisting Hamiltonian can achieve quantum-enhanced sensitivity without entanglement.
For the second example, we consider the Ising-type non-linear interaction $H_0=\sum_{i=1}^N\sigma_i^z\sigma_{i+1}^z$.
In Ref.~\cite{li2019sensitivity}, it shows that the maximal QFI after optimized over all possible separable states scales as $\max_{|\Psi_{\rm sep}\rangle}\{F_\mu\}\propto N t^2$, the same as the standard quantum limit for linear interferometry.
Thus, the non-linear metrology scheme applying the Ising Hamiltonian cannot achieve quantum-enhanced sensitivity without entanglement.
In Table~\ref{tab:table20}, we present the scaling behaviour of QFI with respect to system size using different interacting Hamiltonians in the non-linear metrology.

Although it seems that non-linear metrology can provide quantum-enhanced sensitivity without entanglement, it has some drawbacks as well.
First, the parameter to be estimated in the non-linear metrology is the coupling strength, while typically we are interested in estimating field strengths, which limits the application scenarios of the non-linear metrology.
Second, to maintain the energy of the quantum many-body system to be extensive, the coupling strength is typically dependent on the system size, such as the hyperfine coupling strength in semiconductor quantum dots reduces as the number of nuclear spin increases~\cite{hanson2007spins}.
Thus, when taking into account this size dependence, the overall scaling of the sensitivity with the system size will be diminished.

\subsection{Dynamic sensing scheme\label{sec:general_dynamic_sensing}}
The dynamic sensing scheme can be treated as the concurrent sensing scheme that the entangled state preparation occurs simultaneously with the parameter encoding~\cite{hayes2018making}.
For instance, we can add non-linear terms to the original linear interferometer Hamiltonian to assist the quantum metrology.
Specifically, the Hamiltonian to encode the parameter now  becomes
\begin{equation}
H_\lambda=H_0+\lambda H_1,
\end{equation}
where $H_0$ can be regarded as the Hamiltonian extension to the interferometer~\cite{fraisse2017hamiltonian}.
When $H_0$ is added to the Hamiltonian, the QFI to estimate $\lambda$ becomes parameter- and time-dependent.
Specifically, when we assume the Hamiltonian $H_\lambda$ is time-independent and the probe state is pure, we can estimate the parameter $\lambda$ from the evolved state $|\Psi(t)\rangle=e^{-iH_\lambda t}|\Psi_0\rangle$, and the corresponding QFI is 
\begin{equation}
\label{eq:general_dyanmic_qfi}
F_\lambda(t)=4\text{Var}_{|\Psi_0\rangle}\left[\int_0^t e^{iH_\lambda s}H_1 e^{-iH_\lambda s}ds\right].
\end{equation}
There are a few implications by adding non-linear terms to the linear interferometer.
First, the addition of $H_0$ will not change the ultimate sensitivity limit, namely, we always have $F_\lambda\leq  t^2||H_1||^2=N^2t^2$, corresponding to the Heisenberg limit for the linear interferometer. 
Second, the addition of $H_0$ can help the sensitivity surpassing the standard quantum limit for the linear interferometry, with the initial state restricted to be separable states.


As an example, we consider the non-linear term $H_0=\sigma_0^z\sum_{i=1}^N\sigma_i^z$ and the linear term $H_1=\sum_{i=1}^N\sigma_i^y$.
Namely, we employ the central spin Hamiltonian, $H_\lambda=\sigma_0^z\sum_{i=1}^N\sigma_i^z+\lambda \sum_{i=1}^N\sigma_i^y$, to implement the dynamic sensing scheme.
The unitary time evolution $U_\lambda=e^{-iH_\lambda t}$ can be regarded as the entangled state preparation occurs simultaneously with the parameter encoding.
In Ref.~\cite{ding2022dynamic}, we show that, with the appropriate interrogation time $t_s$, the dynamic QFI can exhibit the Heisenberg scaling $F_\lambda\propto N^2t_s^2$, with the initial probe state only needs to be an appropriate separable state.
Thus, the general dynamic sensing scheme can also be regarded as a method to realize quantum-enhanced sensing without entanglement~\cite{braun2018quantum}.

\subsection{Criticality-based metrology}

\subsubsection{Ground state overlapping scheme}
For the quantum many-body system that exhibits quantum phase transition, we denote the parameter-dependent Hamiltonian as $H(\lambda)\equiv H_\lambda$ for convenience.
Generally, we can estimate $\lambda$ from thermal equilibrium state $\rho(\lambda)=e^{-\beta H(\lambda)}/Z$, where $\beta$ is the inverse temperature and $Z=\text{Tr}\left[e^{-\beta H(\lambda)}\right]$ is the partition function~\cite{garcia2024estimation,fundamental2025abiuso,troiani2018quantum}.
With the spectral decomposition of the Hamiltonian, $H(\lambda)|\Psi_n(\lambda)\rangle=E_n(\lambda)|\Psi_n(\lambda)\rangle$, the QFI to estimate $\lambda$ from the thermal state $\rho_\lambda$ can be calculated as follows:
\begin{equation*}
\begin{aligned}
F_\lambda=\sum_n&\frac{(\partial_\lambda p_n)^2}{p_n}\\
&+2\sum_{n\neq m}\frac{(p_n-p_m)^2}{p_n+p_m}\frac{|\langle \Psi_n(\lambda)|{\partial_\lambda H(\lambda)}|\Psi_m(\lambda)\rangle|^2}{(E_n-E_m)^2},
\end{aligned}
\end{equation*}
with $p_n=\frac{e^{-\beta E_n}}{\sum_n e^{-\beta E_n}}$ and $\partial_\lambda H(\lambda)\equiv\frac{\partial H(\lambda)}{\partial\lambda}$.
For criticality-based equilibrium sensing schemes, we are particularly interested in estimating  $\lambda$ from the parameter-dependent ground state $|\Psi_0(\lambda)\rangle$, which is the low temperature limit $\beta\rightarrow \infty$ for the thermal state.
Thus, the corresponding static QFI for the ground state overlapping scheme can be calculated as
\begin{equation}
\label{eq:groundstate_overlapping_qfi}
F_\lambda^{(g)}=4\sum_{n\neq 0}\frac{\left|\langle\Psi_0(\lambda)|{\partial_\lambda H(\lambda)}|\Psi_n(\lambda)\rangle\right|^2}{\left[E_0(\lambda)-E_n(\lambda)\right]^2}.
\end{equation}
If we denote the energy gap $\Delta(\lambda)=E_1(\lambda)-E_0(\lambda)$, the upper bound for the static QFI can be obtained as follows~\cite{fundamental2025abiuso}:
\begin{equation}
\label{eq:ground_state_overlapping_upper_bound}
F_\lambda^{(g)}\leq \frac{4}{\Delta(\lambda)}\text{Var}_{|\Psi_0(\lambda)\rangle}[\partial_\lambda H(\lambda)].
\end{equation}
The expression in Eq.~\eqref{eq:groundstate_overlapping_qfi} resembles the second-order energy correction in time-independent perturbation theory and it is exactly 4 times of the fidelity susceptibility, $F_\lambda^{(g)}=4\chi_F(\lambda)$.
For typical second-order quantum phase transitions, when approaching the phase transition point $\lambda_c$, the energy gap $\Delta(\lambda_c)=E_0(\lambda_c)-E_1(\lambda_c)$ vanishes at thermodynamic limit ($N\rightarrow\infty$), leading to the divergence behaviour of $F_\lambda^{(g)}$ at $\lambda_c$.
This high susceptibility at the phase transition point is the intuition to exploit quantum criticality to enhance the sensitivity in the estimation of the driving parameter.
Alternatively, for a quantum many-body system with finite size $N$, we can obtain the scaling behaviour of the static QFI with the system size at the pseudo-critical point as $F_\lambda^{(g)}(\lambda_c)\propto N^\alpha$, where $\alpha$ is the scaling exponent.
Specifically, the pesudo-critical point $\lambda_c(N)$ is determined as the value of $\lambda$ that achieves the maximal fidelity susceptibility $\chi_F(\lambda)$.
For instance, Ref.~\cite{rams2018at} considered the ground state overlapping scheme using the ferromagnetic XXZ spin-$\frac{1}{2}$ spin chain in the external field, which exhibits the scaling exponent $\alpha>2$, achieving the so-called \textit{super-Heisenberg scaling}.


However, accompanied with the energy gap closing at the critical point, to implement the ground state overlapping scheme, the time needed for the adiabatic driving also diverges.
This is the so-called \textit{critical slowing down problem}.
In other words, for a finite-size quantum many-body system, the time needed to maintain in the ground state when the driving parameter approaches the critical point, also scales with $N$.
For instance, after taking into account this time scaling, Ref.~\cite{rams2018at} has shown that the apparent super-Heisenberg scaling for the ground state overlapping scheme using XXZ spin chain will return to the conventional Heisenberg scaling.
However, for the ground state overlapping scheme in Ref.~\cite{rams2018at}, the evolution time taken into account for the adiabatic driving is only qualitatively defined.
To quantitatively take into account the evolution time, we have to investigate nonequilibrium sensing schemes.

\subsubsection{Sudden quench scheme\label{sec:review_sudden_quench}}
The QFI for the ground state overlapping scheme in Eq.~(\ref{eq:groundstate_overlapping_qfi}) lacks an explicit time-dependence, making it difficult to quantitatively analyse the scaling behaviour in practice.
Thus, the sudden quench scheme is proposed to implement the non-equilibrium criticality-based metrology~\cite{rams2018at}, where the time-dependence of the QFI can be exactly analysed.
For the sudden quench scheme, the ground state at the critical point $|\Psi_0(\lambda_c)\rangle$ is employed as the probe state, while the parameter encoding is governed by the unitary evolution $U=e^{-iH(\lambda_c+\delta\lambda)t}$.
Here, $\delta\lambda$ is a slight change of the driving parameter near the critical point, and it is the parameter to be estimated.
Namely, we can estimate $\delta\lambda$ from the evolved state $|\Psi(t)\rangle=e^{-iH(\lambda_c+\delta\lambda)t}|\Psi_0(\lambda_c)\rangle$.
Particularly, when $\delta\lambda\rightarrow 0$, the corresponding dynamic QFI takes the analytic form as follows:
\begin{equation}
\label{eq:sudden_quench_critical}
F_{\delta\lambda}(t) = 16 \sum_{n \neq 0} \frac{\sin^2 \left( \frac{\omega_{n0}t}{2} \right)}{\omega_{n0}^2} \abs{\langle{\Psi_n(\lambda_c)}|{\partial_\lambda H}({\lambda_c})|{\Psi_0(\lambda_c)\rangle}}^2,
\end{equation}
where $\omega_{n0} = E_n(\lambda_c) - E_0(\lambda_c)$.
Clearly, the QFI for the sudden quench scheme exhibits an explicit time dependence.
Ref.~\cite{rams2018at} has argued the equivalence between the ground state overlapping scheme and the sudden quench scheme.
In Sec.~\ref{sec:ground_sudden_relation}, we will establish the quantitative relation between these two criticality-based sensing schemes.

\subsubsection{Dynamic framework for critical metrology\label{sec:review_dynamic_critical}}
As an implementation of the non-equilibrium criticality-based metrology, the sudden quench scheme explicitly takes into account the evolution time, thus avoids the critical slowing down problem, however, the probe state, which is the ground state at the critical point, is usually highly entangled.
Therefore, it is difficult to distinguish the origin of the sensitivity enhancement, whether from the entanglement in the probe state or from the criticality of the quantum many-body system.
To exclude the entanglement in the initial probe state, the dynamic framework for critical metrology is proposed~\cite{chu2021dynamic}.
Different from the sudden quench scheme, the dynamic critical sensing scheme uses separable states as the initial probe state, while the Hamiltonian to encode the parameter is prepared near the phase transition point.

To be specific, for the dynamic critical sensing, we choose the separable state $|\Psi_{\rm sep}\rangle$ as the initial probe state, and the parameter encoding is governed by the Hamiltonian $H(\lambda_c+\delta\lambda)$.
Here, the slight change $\delta\lambda$ of the driving parameter near the critical point $\lambda_c$ is estimated from the time-evolved state $|\Psi(t)\rangle=e^{-iH(\lambda_c+\delta\lambda)t}|\Psi_{\rm sep}\rangle$.
The corresponding dynamic QFI when $\delta\lambda\rightarrow 0$ can be calculated as follows:
\begin{equation}
F_{\delta\lambda}(t)=4\text{Var}_{|\Psi_{\rm sep}\rangle}\left[\int_0^t e^{iH(\lambda_c)s}\partial_\lambda H(\lambda_c)e^{-iH(\lambda_c)s}ds\right].
\end{equation}
By comparing with the QFI for the general dynamic sensing scheme in Eq.~(\ref{eq:general_dyanmic_qfi}), we find that the dynamic critical sensing scheme (where we assume $H(\lambda)=H_0+\lambda H_1$) can be regarded as the special case of the general dynamic sensing scheme where the parameter encoding Hamiltonian is prepared at the critical point.

Ref.~\cite{chu2021dynamic} has proposed using the quantum Rabi model to implement the dynamic critical sensing scheme.
It reveals that the sensitivity is significantly enhanced at the quantum phase transition.
However, since the Hilbert space of the quantum Rabi model is infinite-dimensional, the system size is actually difficult to be well-defined.
In this study, we will focus on investigating dynamic critical sensing using finite-dimensional quantum many-body systems, such as various quantum many-spin systems.
Thus, the scaling behaviour of the dynamic QFI with respect the system size as well as the interrogation time can be exactly analysed for the dynamic critical sensing scheme.



\subsubsection{Ramsey-like sensing scheme}
%

A Ramsey-like sensing scheme exploiting quantum criticality is proposed in Ref.~\cite{frerot2018quantum}, where the equilibrium ground state near the critical point serves as the probe state for linear interferometry.
Specifically, let $H(\lambda)$ denote the Hamiltonian of a quantum many-body system that exhibits quantum phase transition, its ground state at the critical point denoted by $\vert{}\Psi_0(\lambda_c)\rangle$ is used as the probe state of the interferometer, where a linear Hamiltonian is employed to encode the parameter via the unitary evolution $U_\mu=e^{-i\mu H_1 t}$.
We can then estimate $\mu$ from the evolved state $|\Psi(t)\rangle=U_\mu \vert{}\Psi_0(\lambda_c)\rangle$, and the corresponding QFI can be calculated as follows:
\begin{equation}
F_\mu=4t^2\text{Var}_{\vert{}\Psi_0(\lambda_c)\rangle}\left[H_1\right].
\end{equation}
Ref.~\cite{frerot2018quantum} illustrates this sensing framework by investigating the quantum Ising model.
It demonstrates that significant quantum-enhanced sensitivity for the interferometric parameter estimation can be achieved, by employing the equilibrium state around the quantum critical point as probe states.
Because the parameter-encoding Hamiltonian is linear, the metrological enhancement originates fundamentally from the many-body entanglement present within the critical probe state $\vert{}\Psi_0(\lambda_c)\rangle$.
For this sensing scheme, the enhanced sensitivity is intimately connected to the spin-squeezing parameter of the many-body ground state, which exhibits extreme, critical squeezing in the immediate vicinity of the quantum phase transition.

\section{Relations between different sensing schemes}
In this section, we will illustrate that the general dynamic sensing scheme can be the bridge to connect these various quantum many-body sensing schemes.
Before that, we should present several important properties of the transformed local generator, which is the central quantity for the dynamic sensing scheme.

We consider the unitary parameter encoding process $U_\lambda(t)=e^{-iH_\lambda t}$, governed by the parameter-dependent but time-independent Hamiltonian $H_\lambda$.
Then, the transformed local generator can be represented in the integration form as follows:
\begin{equation}
\label{eq:h_def}
h_\lambda=iU_\lambda^\dagger(t)\frac{\partial}{\partial\lambda}U_\lambda(t)=\int_0^t e^{iH_\lambda s}\frac{\partial H_\lambda}{\partial \lambda}e^{-iH_\lambda s}ds.
\end{equation}
The integrand of the integral is the time-evolved operator in the Heisenberg picture.
Then, using the Baker–Campbell–Hausdorff formula, the transformed local generator can be represented as the expansion in terms of the evolution time as follows:
\begin{equation}
\label{eq:expansion_time}
h_\lambda=-i\sum_{n=0}^\infty\frac{(it)^{n+1}}{(n+1)!}[H_\lambda,\partial_\lambda H_\lambda]_n,
\end{equation}
where we have denoted $\partial_\lambda H_\lambda\equiv \frac{\partial H_\lambda}{\partial\lambda}$, and the nested commutator is defined as $[H_\lambda,\partial_\lambda H_\lambda]_{n+1}=[H_\lambda,[H_\lambda,\partial_\lambda H_\lambda]_n]$, with $[H_\lambda,\partial_\lambda H_\lambda]_0=\partial_\lambda H_\lambda$.
This analytic form of the transformed local generator can be used to analyse the short-time behaviour of the dynamic QFI.
For the quantum many-body metrology, we consider an important family of Hamiltonians that can be represented as $H_\lambda=H_0+\lambda H_1$.
Thus, the leading terms of the expansion in Eq.~(\ref{eq:expansion_time}) is
\begin{equation}
h_\lambda=t H_1 +\frac{t^2}{2}\left(i[H_0,H_1]\right)+\mathcal{O}(t^3).
\end{equation}
It indicates that when the evolution time is vanishingly short, the dynamic QFI is dominated by the $H_1$ term, and the effect from the $H_0$ term only appears in the second-order expansion.

Furthermore, when we make measurement on the evolved state $|\Psi(t)\rangle=U_\lambda(t)|\Psi_0\rangle$ by measuring the Hermitian operator $\hat{A}$, the corresponding signal-to-noise ratio is ${\rm SNR}=\frac{\left|\frac{\partial}{\partial\lambda}\langle\Psi(t)|\hat{A}|\Psi(t)\rangle\right|^2}{\langle\Psi(t)|\hat{A}^2|\Psi(t)\rangle-(\langle\Psi(t)|\hat{A}|\Psi(t)\rangle)^2}$.
Particularly, in terms of the transformed local generator, the signal-to-noise ratio can be calculated as follows:
\begin{equation}
\label{eq:measurement_SNR}
{\rm SNR} = \frac{\left\vert{} \langle \Psi_0 \vert{} [h_\lambda, \hat{A}_H] \vert{} \Psi_0 \rangle \right\vert{}^2}{\text{Var}_{|\Psi_0\rangle}[\hat{A}_H]},
\end{equation}
where the Heisenberg-evolved measurement operator is $\hat{A}_H\equiv U_\lambda^\dagger(t) \hat{A} U_\lambda(t)$.

\subsection{Perturbative expansion of the transformed local generator\label{sec:tlg_perturbative_expansion}}

Apart from the transformed local generator expanded by the evolution time, we can also expand the transformed local generator in terms of the estimation parameter $\lambda$.
Specifically, we consider the dynamic sensing scheme governed by the parameter-dependent Hamiltonian $H_\lambda=H_0+\lambda H_1$, and according to Eq.~(\ref{eq:h_def}),  the transformed local generator $h_\lambda=\int_0^t e^{iH_\lambda s}H_1e^{-iH_\lambda s}ds$.
Now, we make perturbative expansion of this transformed local generator in terms of $\lambda$.



For the expansion, we transform the original Hamiltonian to the interaction picture defined by $H_0$ and apply the time-dependent perturbation theory.
The unitary time evolution operator in the interaction picture is $U_I(t)=e^{iH_0t}U_\lambda(t)$.
Then from the Schr\"{o}dinger equation, we obtain
\begin{equation}
i\frac{\partial U_I(t)}{\partial t}=\lambda e^{iH_0t}H_1e^{-iH_0t}U_I(t).
\end{equation}
Thus, the solution of the time-evolution operator in the interaction picture is $U_I(t)=\mathcal{T}\exp[-i\lambda\int_0^t\tilde{H}_1(s)ds]$, with $\mathcal{T}$ being the time-ordering operator and $\tilde{H}_1(s)\equiv e^{iH_0 s}H_1e^{-iH_0 s}$.
Therefore, the transformed local generator can be calculated as
\begin{equation}
\label{eq:tlg_interaction}
h_\lambda=\int_0^tdt_1U_I^\dagger(t_1)e^{iH_0t_1}H_1e^{-iH_0t_1}U_I(t_1).
\end{equation}
According to the time-dependent perturbation theory, the time evolution operator in the interaction picture can be calculated using the Dyson series as follows:
\begin{equation*}
\begin{aligned}
U_I(t)=&1-i\lambda \int_0^tdt_1\tilde{H}_1(t_1)\\
&-\lambda^2\int_0^tdt_1\int_0^{t_1}dt_2\tilde{H}_1(t_1)\tilde{H}_1(t_2)+\mathcal{O}(\lambda^3).
\end{aligned}
\end{equation*}
Substituting this expansion to Eq.~(\ref{eq:tlg_interaction}), provides the full perturbative series for the transformed local generator:
\begin{equation}
\label{eq:tlg_expansion}
    h_\lambda = \sum_{n=0}^\infty \lambda^n h^{(n)},
\end{equation}
where the operator coefficients $h^{(n)}$ are given by
\begin{equation}
\label{eq:tlg_expansion_orders}
\begin{aligned}
    h^{(0)} &= \int_0^t ds\, \tilde{H}_1(s), \\
    h^{(1)} &= i \int_0^t ds \int_0^s ds_1 \left[\tilde{H}_1(s_1), \tilde{H}_1(s)\right], \\
    h^{(n)} &= i^n \int_0^t ds \int_0^s ds_1 \dots \int_0^{s_{n-1}} ds_n  \\
    &\quad \times \left[\tilde{H}_1(s_n), \dots \left[\tilde{H}_1(s_1), \tilde{H}_1(s)\right]\dots\right].
\end{aligned}
\end{equation}
This expansion isolates the $\lambda$-dependence into closed-form nested commutators.

%

From this expansion, we can readily obtain the time derivative of the transformed local generator as
\begin{equation}
\label{eq:tlg_drivative}
\frac{\partial h_\lambda}{\partial t}=\tilde{H}_1(t)-i\lambda\int_0^tdt^\prime[\tilde{H}_1(t),\tilde{H}_1(t^\prime)]+\mathcal{O}(\lambda^2).
\end{equation}
This equation resembles the Kubo formula~\cite{kubo1957statistical}, representing the linear response of the observable $h_\lambda$ to the perturbation.
Besides, for practical applications of this perturbative expansion, the infinite series in Eq.~(\ref{eq:tlg_expansion}) must be truncated. 
For a truncated expansion $h_\lambda \approx \sum_{n=0}^k \lambda^n h^{(n)}$ to remain a physically valid observable (and to guarantee a real-valued QFI), it is necessary that each operator coefficient $h^{(n)}$ is strictly Hermitian on its own.
In Appendix~\ref{sec:hermiticity_tlg}, we provide a rigorous proof of this property using mathematical induction.

After obtained the expansion of the transformed local generator, we now expand the QFI in terms of $\lambda$.
We consider the probe state to be a pure state $|\Psi_0\rangle$, then the QFI to estimate $\lambda$ from the evolved state $|\Psi(t)\rangle=U_\lambda(t)|\Psi_0\rangle$ is $F_\lambda = 4 \text{Var}_{|\Psi_0\rangle}[h_\lambda]$.
Utilizing the perturbative expansion of the transformed local generator in Eq.~(\ref{eq:tlg_expansion}), we can systematically construct the expansion of the dynamic QFI up to first order as follows:
\begin{equation}
    F_\lambda = 4 \text{Var}_{|\Psi_0\rangle}[h^{(0)}] + 8\lambda \text{Cov}_{|\Psi_0\rangle}[h^{(0)},h^{(1)}]+\mathcal{O}(\lambda^2),
    \label{eq:qfi_full}
\end{equation}
where the covariance of operators with respect to quantum state is defined as $\text{Cov}_{|\Psi\rangle}[\hat{A},\hat{B}]\equiv\frac{1}{2}\langle\Psi| \{\hat{A},\hat{B}\}|\Psi\rangle-\langle \Psi|\hat{A}|\Psi\rangle\langle\Psi| \hat{B}|\Psi\rangle$.
This formulation dictates how $H_0$ enhance or suppress the estimation sensitivity when $\lambda$ is small.

In the regime of weak signal detection, corresponding to the limit of local parameter estimation ($\lambda \rightarrow 0$), the perturbative expansion of the transformed local generator truncates exactly to its zeroth-order term~\cite{mohammdi2024metrology}. 
Consequently, the generator reduces to the time integral of the perturbation in the unperturbed interaction picture, $h_{\lambda = 0} = h^{(0)} = \int_0^t e^{iH_0 s} H_1 e^{-iH_0 s} ds$. 
In this limit, the higher-order nested commutators, which encapsulate the nonlinear dynamical feedback of the encoded parameter, strictly vanish. 
The QFI simplifies to the variance of the zeroth-order generator evaluated with respect to the initial pure probe state $\ket{\Psi_0}$, namely, $F_{\lambda = 0} = 4 \text{Var}_{|\Psi_0\rangle}[ h^{(0)}]$. 
This establishes that for an infinitesimally small parameter, the attainable measurement precision is governed entirely by how the unperturbed Hamiltonian $H_0$ drives the perturbation $H_1$ over the total interrogation time $t$.
Furthermore, the signal-to-noise ratio in Eq.~\eqref{eq:measurement_SNR} when $\lambda\rightarrow 0$ can be calculated as follows:
\begin{equation}
\label{eq:sudden_quench_snr}
\lim_{\lambda \rightarrow 0} {\rm SNR} = \frac{\left\vert{} \langle \Psi_0 \vert{} [h^{(0)}, e^{i H_0 t} \hat{A} e^{-i H_0 t}] \vert{} \Psi_0 \rangle \right\vert{}^2}{\text{Var}_{|\Psi_0\rangle}[e^{i H_0 t} \hat{A} e^{-i H_0 t}]}.
\end{equation}

Apart from the expansion in terms of the estimation parameter $\lambda$, we can treat the $H_0$ term as perturbation as well.
To be specific, we rewrite the parameter encoding Hamiltonian as $H_\lambda=\mu H_0+\lambda H_1$ and expand the corresponding transformed local generator in terms of $\mu$.
The detailed derivation and analytic result on this perturbation expansion is provided in Appendix~\ref{sec:perturbative_expansion}, where we also give an example to illustrate the utility of this expansion.

Now, we consider the central spin model as an example to apply the perturbative expansion in Eq.~(\ref{eq:tlg_expansion}) and Eq.~(\ref{eq:qfi_full}).
The Hamiltonian of the homogeneous central spin model is as follows:
\begin{equation}
\label{eq:central_spin_Hamiltonian}
H_\lambda=\frac{A}{N}\sigma_0^z\sum_{i=1}^N\sigma_i^z+\lambda\sum_{i=1}^N\sigma_i^y,
\end{equation}
where $\frac{A}{N}$ represents the coupling strength between the central spin and the bath spins.
This model can be used to describe the semiconducting quantum dots, where the coupling strength corresponds to the hyperfine coupling, which is typically dependent on the number of the nuclear spins that the electron wave envelope overlaps~\cite{hanson2007spins}.
With $H_0=\frac{A}{N}\sigma_0^z\sum_{i=1}^N\sigma_i^z$ and $H_1=\sum_{i=1}^N\sigma_i^y$, the zero-th order expansion of the transformed local generator in Eq.~(\ref{eq:tlg_expansion_orders}) can be exactly calculated as follows:
\begin{equation}
\label{eq:csm_h0}
    h^{(0)} = \frac{N}{2A}\sin\left(\frac{2At}{N}\right) \Sigma_y - \frac{N}{2A}\left[1 - \cos\left(\frac{2At}{N}\right)\right] \sigma_0^z \Sigma_x,
\end{equation}
where we have denoted $\Sigma_{\alpha=x,y,z}=\sum_{i=1}^N\sigma_i^\alpha$.
Furthermore, for the first-order expansion, we have 
\begin{equation}
\label{eq:h1_generator}
    h^{(1)} = \sigma_0^z \Sigma_z \left[ \frac{Nt}{A} - \frac{N^2}{2A^2}\sin\left(\frac{2At}{N}\right) \right].
\end{equation}
To implement the dynamic sensing scheme, we take the probe state to be the separable state 
$|\Psi_0\rangle=|+\rangle_0\otimes|+\rangle_x^{\otimes N}$, where $|+\rangle_0=\frac{|0\rangle+|1\rangle}{\sqrt2}$ and $|+\rangle_x=\frac{|0\rangle+|1\rangle}{\sqrt2}$.
Namely, all qubits are prepared in the positive eigenstate of \(\sigma^x\).
According to Eq.~(\ref{eq:qfi_full}), the leading order contribution to the QFI is determined by the variance term
\begin{equation}
\label{eq:csm_expansion_variance}
    \text{Var}_{|\Psi_0\rangle}[h^{(0)}] = \frac{N^3}{A^2}\sin^2\left(\frac{2At}{N}\right) + \frac{N^4}{A^2}\left[1 - \cos\left(\frac{2At}{N}\right)\right]^2.
\end{equation}
If we choose the evolution time $t=t_s=\frac{\pi N}{4A}$, it explicitly demonstrates that the leading order contribution to the QFI reaches the Heisenberg scaling, $F_{\lambda=0}\propto N^2t_s^2$.
Next, for the covariance term in Eq.~(\ref{eq:qfi_full}), we can check that it is exactly zero:
\begin{equation}
\label{eq:csm_expansion_covariance}
\text{Cov}_{|\Psi_0\rangle}[h^{(0)}, h^{(1)}] = 0.
\end{equation}
Thus, we conclude that the first-order correction to the QFI identically vanishes. 
The metrological precision up to the first order in $\lambda$ is completely captured by the zeroth-order variance $4\text{Var}_{|\Psi_0\rangle}[h^{(0)}]$. 
Therefore, Eq.~(\ref{eq:csm_expansion_covariance}) demonstrates that the Heisenberg-limited enhancement dynamically generated by the central spin interaction is inherently robust against first-order perturbations in the target parameter.

\subsection{Relation between the dynamic sensing scheme and the Ramsey sensing scheme\label{sec:relation_ramsey_dynamic}}

For the general parameter encoding governed by the unitary evolution $U_\lambda(t)$, with the probe state $|\Psi_0\rangle$, we can find the upper bound for the dynamic QFI as follows:
\begin{equation}
\label{eq:dynamic_QFI_upper_bound}
F_\lambda\leq 4\left(\int_0^t ds\sqrt{\text{Var}_{|\Psi_0\rangle}\left[\frac{\partial h_\lambda(s)}{\partial s}\right]}\right)^2,
\end{equation}
where $h_\lambda(s)=iU_\lambda^\dagger(s)\frac{\partial}{\partial\lambda}U_\lambda(s)$ is the transformed local generator as defined before.
The details on the derivation of this inequality can be found in Appendix B.
For the dynamic sensing scheme, we consider the unitary evolution $U_\lambda=e^{-iH_\lambda t}$, where $H_\lambda$ is the parameter-dependent but time-independent Hamiltonian.
Thus, the inequality in Eq.~(\ref{eq:dynamic_QFI_upper_bound}) can be represented as
\begin{equation}
\label{eq:the_dynamic_QFI_bound}
F_\lambda\leq 4\left(\int_0^t ds\sqrt{\text{Var}_{|\Psi_0\rangle}\left[e^{iH_\lambda s}\partial_\lambda H_\lambda e^{-iH_\lambda s}\right]}\right)^2,
\end{equation}
where $\partial_\lambda H_\lambda\equiv\frac{\partial H_\lambda}{\partial\lambda}$ and we have used that $\frac{\partial h_\lambda}{\partial t}=U_\lambda^\dagger\partial_\lambda H_\lambda U_\lambda$ or by taking the derivative of the transformed local generator in Eq.~(\ref{eq:h_def}).
Particularly, by utilizing the mean value theorem for integral, we have $\int_0^t ds\sqrt{\text{Var}_{|\Psi_0\rangle}\left[e^{iH_\lambda s}\partial_\lambda H_\lambda e^{-iH_\lambda s}\right]}=t\sqrt{\text{Var}_{|\Psi_0\rangle}\left[e^{iH_\lambda t_0}\partial_\lambda H_\lambda e^{-iH_\lambda t_0}\right]}$, with $0\leq t_0\leq t$.
Therefore, the inequality above can be further represented as
\begin{equation}
\label{eq:upper_bound_dynamic_QFI}
F_\lambda\leq 4t^2\text{Var}_{|\Psi_0\rangle}\left[e^{iH_\lambda t_0}\partial_\lambda H_\lambda e^{-iH_\lambda t_0}\right],
\end{equation}
and if we denote the evolved state $|\Psi(t_0)\rangle=e^{-iH_\lambda t_0}|\Psi_0\rangle$, it can also be represented as 
\begin{equation}
F_\lambda\leq 4t^2\text{Var}_{|\Psi(t_0)\rangle}[\partial_\lambda H_\lambda].
\end{equation}
This inequality indicates that the dynamic QFI for a general unitary parameter encoding is upper bounded by the fluctuation of the parameter derivative of the Hamiltonian.

To build the relation between the two-step Ramsey sensing scheme in Sec.~\ref{sec:two_step_ramsey} and the dynamic sensing scheme in Sec.~\ref{sec:general_dynamic_sensing}, we assume the parameter encoding Hamiltonian taking the form: $H_\lambda=H_0+\lambda H_1$.
We are particularly interested in the situation that $\lambda\rightarrow 0$, and according to the perturbation expansion in Eq.~(\ref{eq:tlg_expansion}), the transformed local generator exactly at $\lambda=0$ is $h_{\lambda=0}=\int_0^t e^{iH_0s}H_1e^{-iH_0s}ds$.
Thus, we have $\frac{\partial h_{\lambda=0}}{\partial t}=e^{iH_0t}H_1e^{-iH_0t}$ and according to Eq.~(\ref{eq:dynamic_QFI_upper_bound}), we obtain the upper bound for the dynamic QFI exactly at $\lambda=0$ as $F_{\lambda=0}\leq 4\left(\int_0^t ds\sqrt{\text{Var}_{|\Psi_0\rangle}[e^{iH_0 s}H_1e^{-iH_0s}]}\right)^2$.
Similarly, by applying the mean value theorem of integral, we obtain that
\begin{equation}
\label{eq:dynamic_QFI_bound}
F_{\lambda=0}\leq 4t^2\text{Var}_{|\Psi_0\rangle}\left[e^{iH_0 t_0}H_1 e^{-iH_0 t_0}\right],
\end{equation}
with $0\leq t_0\leq t$.
This inequality is reminiscent of Eq.~(\ref{eq:qfi_two_step_ramsey}), the QFI for the two-step Ramsey sensing scheme that we have considered in Sec.~\ref{sec:two_step_ramsey}.
We recall that, for the typical two-step Ramsey scheme,  the non-linear Hamiltonian $H_0$ is used to prepare the entangled probe state, while the linear Hamiltonian $H_1$ is applied to encode the parameter.
Thus, the right hand side of Eq.~(\ref{eq:dynamic_QFI_bound}) can be regarded as the QFI for a two-step Ramsey sensing scheme.
Correspondingly, if we apply $H_\lambda=H_0+\lambda H_1$ to realize the dynamic sensing scheme, which can be regarded that the entangled state preparation occurs simultaneously with the parameter encoding, the left hand side of Eq.~(\ref{eq:dynamic_QFI_bound}) will correspond to the dynamic QFI when $\lambda\rightarrow 0$.
Crucially, the inequality in Eq.~(\ref{eq:dynamic_QFI_bound}) indicates that, with the same separable state $|\Psi_0\rangle$ as the probe state, if $H_0$ cannot provide metrological gain in the two-step Ramsey sensing scheme, namely $\max_{t_1}\left\{\text{Var}_{|\Psi_0\rangle}[e^{iH_0t_1}H_1e^{-iH_0t_1}]\right\}\propto N^\alpha$ with $\alpha\leq 1$, then the corresponding dynamic sensing scheme when $\lambda\rightarrow 0$ cannot surpass the standard quantum limit either.

To confirm the validity of the inequality in Eq.~(\ref{eq:dynamic_QFI_bound}), again, we consider the central spin model [with the Hamiltonian in Eq.~(\ref{eq:central_spin_Hamiltonian})] as the example.
For the two-step Ramsey sensing scheme, we apply the non-linear Hamiltonian $H_0=\frac{A}{N}\sigma_0^z\sum_{i=1}^N\sigma_i^z$ to prepare the entangled state from the initial separable state $|\Psi_0\rangle=|+\rangle_0\otimes|+\rangle_i^{\otimes N}$.
Then, the parameter encoding is governed by the linear Hamiltonian $H_1=\sum_{i=1}^N \sigma_i^y$.
We find that $\max_{t_p}\left\{\text{Var}_{|\Psi_0\rangle}[e^{iH_0t_p}H_1e^{-iH_0t_p}]\right\}= N^2$, and the maximal is obtained when $t_p=\frac{\pi N}{4A}$.
Thus, it indicates that the two-step Ramsey sensing scheme can achieve the Heisenberg scaling.
Therefore, the inequality in Eq.~(\ref{eq:dynamic_QFI_bound}) indicates that the dynamic sensing scheme that straightforwardly utilizes the central spin Hamiltonian in Eq.~(\ref{eq:central_spin_Hamiltonian}) to encode the parameter has the potential to achieve the sensitivity that surpasses the standard quantum limit.
As discussed in Sec.~\ref{sec:tlg_perturbative_expansion}, when $\lambda\rightarrow 0$, the transformed local generator $h_{\lambda=0}=h^{(0)}$ is presented in Eq.~(\ref{eq:csm_h0}) and the corresponding dynamic QFI is $F_{\lambda=0}=4\text{Var}_{|\Psi_0\rangle}[h^{(0)}]$, where the variance is presented in Eq.~(\ref{eq:csm_expansion_variance}).
If we choose the evolution time of the dynamic sensing scheme as $t_s=\frac{\pi N}{4A}$, then the dynamic QFI $F_{\lambda=0}=\frac{16}{\pi^2}(1+N)Nt_s^2$, indicating the Heisenberg scaling as well.
As we have discussed above, since the right hand side of Eq.~(\ref{eq:dynamic_QFI_bound}) can be regarded as the QFI for the two-step Ramsey sensing scheme, if we choose $t_0=t_p=\frac{\pi N}{4A}$, it becomes $4t_s^2N^2$.
Since $t_0=t_s$ and $\frac{16}{\pi^2}(1+N)N< 4N^2$ for $N\geq 1$, the validity of the inequality in Eq.~(\ref{eq:dynamic_QFI_bound}) is confirmed.

\subsection{Enhancement ratio and the no-go theorem\label{sec:no_go_theorem}}

\begin{table*}
\caption{\label{tab:table20}Scaling behaviour of non-linear Hamiltonians in non-linear metrology and dynamic sensing schemes. We suppose $H_1=\sum_{i=1}^N\sigma_i^x$, $\tilde{H}_1(t)=e^{iH_0t}H_1e^{-iH_0t}$, $h_{\lambda=0}(t)=\int_0^t \tilde{H}_1(s)ds$ and $h_{\lambda}(t)=\int_0^t e^{i(H_0+\lambda H_1)s}H_1e^{-i(H_0+\lambda H_1)s}ds$.}
\begin{ruledtabular}
\begin{tabular}{ccccc}
$H_0$&$\max\limits_{|\Psi_{\rm sep}\rangle}\{\text{Var}_{|\Psi_{\rm sep}\rangle}[H_0]\}$&$\max\limits_{|\Psi_{\rm sep}\rangle,t}\{\text{Var}_{|\Psi_{\rm sep}\rangle}[\tilde{H}_1(t)]\}$&$\max\limits_{|\Psi_{\rm sep}\rangle,t}\left\{\frac{\Var_{|\Psi_{\rm sep}\rangle}[h_{\lambda=0}(t)]}{Nt^2}\right\}$&$\max\limits_{|\Psi_{\rm sep}\rangle,t}\left\{\frac{\Var_{|\Psi_{\rm sep}\rangle}[h_{\lambda}(t)]}{Nt^2}\right\}$\\ \hline
$\sum_{i=1}^N\sigma_i^z$&$N$&$N$&$1$&$1$\\ 
$\sum_{i=1}^{N-1}\sigma_i^z \sigma_{i+1}^z$&$N$&$N$&$1$&$1$\\
$\sigma_0^z\sum_{i=1}^{N} \sigma_{i+1}^z$&$N^2$&$N^2$&$N$&$N$\\
$(\sum_{i=1}^{N} \sigma_{i}^z)^2$&$\frac{N(N-1)^3}{8(2N-3)}$&$N^2$&$N$&$N$\\
$\prod_{i=1}^N\sigma_i^z$&$1$&$N^2$&$N$&$N$\\
\end{tabular}
\end{ruledtabular}
\end{table*}

In the last subsection, using the inequality in Eq.~(\ref{eq:dynamic_QFI_bound}), we discussed the metrological utility of the non-linear Hamiltonian $H_0$ which is added to the linear interferometry to implement the dynamic sensing scheme.
Here, we generalize the discussion to the dynamic sensing scheme which is extended from the non-linear metrology.
To be specific, we still consider the dynamic sensing scheme governed by the Hamiltonian in the general form as $H_\lambda=H_0+\lambda H_1$, but $H_1$ can be non-linear as well.

Before making discussions on the quantum enhancement of the generalized dynamic sensing scheme, we first recall the definition on the generalized QFI upper bounds for non-linear metrology as introduced in Ref.~\cite{imai2025metrological}.
In the absence of $H_0$, the parameter encoding is governed by $H_\lambda=\lambda H_1$ and when $H_1$ includes non-linear terms, it corresponds to non-linear metrology.
Since $\lambda$ is a multiplier, the QFI to estimate $\lambda$ with a pure probe state $|\Psi_0\rangle$ is still $F_\lambda=4\text{Var}_{|\Psi_0\rangle}[H_1]$.
Now, the generalized standard quantum limit is defined as $\mathcal{C}_{\rm SQL}(H_1)\equiv \max_{|\Psi_\text{sep}\rangle}\left\{\text{Var}_{|\Psi_\text{sep}\rangle}[H_1]\right\}\propto N^\alpha$, where the maximization is optimized over all possible separable states~\cite{pezze2016witnessing}.
Here, due to the convexity of QFI, the optimization can be done over only pure states.
Meanwhile, the generalized Heisenberg limit is defined as $\mathcal{C}_\text{HL}(H_1)\equiv \max_{|\Psi\rangle}\left\{\text{Var}_{|\Psi\rangle}[H_1]\right\}\propto N^\beta$, where the maximization is optimized over all possible quantum states, including entangled states.
In fact, we can prove that $\mathcal{C}_{\rm HL}(H_1)=||H_1||^2/4$, where the spectral semi-norm is defined as the difference between the largest eigenvalue and the smallest eigenvalue.
Ref.~\cite{imai2025metrological} argued that if $\beta >\alpha$, then the Hamiltonian $H_1$ is said to be metrologically useful.

We continue to discuss the quantum enhancement of the dynamic sensing scheme with the parameter encoding governed by $H_\lambda=H_0+\lambda H_1$ .
Namely, the extra term $H_0$ is added as the Hamiltonian extension to construct the dynamic sensing scheme.
Just as introduced before, the dynamic QFI with the pure probe state $|\Psi_0\rangle$ is $F_\lambda=4\text{Var}_{|\Psi_0\rangle}[h_\lambda(t)]$, with the transformed local generator $h_\lambda(t)=\int_0^t e^{iH_\lambda s}H_1 e^{-iH_\lambda s}ds$.
For this dynamic sensing scheme, it has shown that~\cite{boixo2007generalized,depasquale2013quantum} the dynamic QFI is upper bounded by $F_\lambda\leq t^2||H_1||^2$, thus it indicates that $\max_{|\Psi\rangle,t}\left\{\frac{1}{t^2}\text{Var}_{|\Psi\rangle}[h_\lambda(t)]\right\}= \mathcal{C}_{\rm HL}(H_1)$, where the maximization is optimized over all possible quantum states and evolution time $t$.
Now, for this general dynamic sensing scheme, to determine the metrological usefulness of $H_0$, we define the enhancement ratio as follows:
\begin{equation}
\label{eq:def_enhancement_ratio}
\mathcal{R}=\frac{1}{\mathcal{C}_\text{SQL}(H_1)}\max_{|\Psi_\text{sep}\rangle,t}\left\{\frac{1}{t^2}{\text{Var}_{|\Psi_\text{sep}\rangle}[h_\lambda(t)]}\right\}\propto N^\gamma,
\end{equation}
where the maximization is optimized over all possible separable probe states and evolution time $t$.
If $\mathcal{R}>1$, we can say that $H_0$ is useful for the dynamic sensing scheme to surpass the standard quantum limit.
Furthermore, if $\gamma>0$, we can say that genuine quantum enhancement with an enhanced scaling  can be achieved, or we can say that quantum-enhanced sensing without entanglement can be achieved for this dynamic sensing scheme.

Furthermore, a loose version of the enhancement ratio can be defined with a specific separable state $|\Psi_\text{sep}\rangle$ and a specific evolution time $t=t_s$.
Namely, we can define
\begin{equation}
\mathcal{R}_0=\frac{\text{Var}_{|\Psi_\text{sep}\rangle}[h_\lambda(t_s)]}{t_s^2\mathcal{C}_\text{SQL}(H_1)}\propto N^{\gamma_0}.
\end{equation}
Clearly, we have $\mathcal{R}\geq \mathcal{R}_0$ and if $\gamma_0>0$, then we can say that the quantum enhanced sensing can be achieved with this specific separable probe state.
As an example, for the central spin model we have considered in Sec.~\ref{sec:relation_ramsey_dynamic}, when $\lambda\rightarrow 0$, with the initial probe state to be the specific separable state $|\Psi_\text{sep}\rangle=|+\rangle_0\otimes|+\rangle_i^{\otimes N}$ and the evolution time $t_s=\frac{\pi N}{4A}$, we can calculate that $\mathcal{R}_0=\frac{16}{\pi^2}(1+N)\propto N$.
Thus, the dynamic sensing scheme using the central spin Hamiltonian can exhibit the quantum enhanced scaling.

After defined the enhancement ratio in Eq.~(\ref{eq:def_enhancement_ratio}), we can now formally give the no-go theorem to determine whether the dynamic sensing scheme governed by $H_\lambda=H_0+\lambda H_1$ can provide the genuine quantum enhancement compared to the interferometry scheme governed by $H_\lambda=\lambda H_1$.
\begin{theorem}
The necessary condition that the dynamic sensing scheme governed by $H_\lambda=H_0+\lambda H_1$ can provide the genuine quantum enhancement---namely the enhancement ratio in Eq.~(\ref{eq:def_enhancement_ratio}) satisfies $\mathcal{R}\propto N^\gamma$, with $\gamma>0$---is that 
\begin{equation}
\label{eq:theorem_1}
\frac{1}{\mathcal{C}_{\rm SQL}(H_1)}\max_{|\Psi_{\rm sep}\rangle,t}\left\{{\rm Var}_{|\Psi_{\rm sep}\rangle}[e^{iH_\lambda t}H_1e^{-iH_\lambda t}]\right\}\propto N^{\alpha_0},
\end{equation}
with $\alpha_0>0$.
Particularly, to achieve the quantum enhanced sensitivity for the dynamic sensing scheme when $\lambda\rightarrow 0$, the necessary condition is that
\begin{equation}
\label{eq:theorem_2}
\frac{1}{\mathcal{C}_{\rm SQL}(H_1)}\max_{|\Psi_{\rm sep}\rangle,t}\left\{{\rm Var}_{|\Psi_{\rm sep}\rangle}[e^{iH_0 t}H_1e^{-iH_0 t}]\right\}\propto N^{\beta_0},
\end{equation}
with $\beta_0>0$. 
\end{theorem}
\begin{proof}
This theorem is the direct consequence of the inequalities in Eq.~(\ref{eq:upper_bound_dynamic_QFI}) and Eq.~(\ref{eq:dynamic_QFI_bound}).
Alternatively, to prove this theorem is equivalent to prove the following inequality:
\begin{equation}
\label{eq:final_scaling_bound}
\begin{aligned}
\max_{|\Psi_{\rm sep}\rangle, t} \left\{ \frac{\text{Var}_{|\Psi_{\rm sep}\rangle}[h_\lambda(t)]}{t^2} \right\} \leq \max_{|\Psi_{\rm sep}\rangle, t} \left\{ \text{Var}_{|\Psi_{\rm sep}\rangle}\left[H_1(t)\right] \right\},
\end{aligned}
\end{equation}
with $H_1(t)=e^{iH_\lambda t} H_1 e^{-iH_\lambda t}$.

We now specialize Eq.~\eqref{eq:the_dynamic_QFI_bound} to an arbitrary $N$-partite separable probe state $|\Psi_{\rm sep}\rangle$ under the Hamiltonian $H_\lambda = H_0 + \lambda H_1$ (for example, the transverse field Ising chain with $H_0 = -\sum_{i=1}^N \sigma_i^z \sigma_{i+1}^z$ and $H_1 = -\sum_{i=1}^N \sigma_i^x$, where $\partial_\lambda H_\lambda = H_1$). Suppose the instantaneous variance of the Heisenberg-evolved generator $H_1(s) \equiv e^{iH_\lambda s} H_1 e^{-iH_\lambda s}$, maximized over all separable probe states and evolution time, obeys the asymptotic system-size scaling
\begin{equation}
V_{\max}(N) \equiv \max_{|\Psi_{\rm sep}\rangle, t} \left\{ \text{Var}_{|\Psi_{\rm sep}\rangle}\left[e^{iH_\lambda t} H_1 e^{-iH_\lambda t}\right] \right\} \propto N^\alpha.
\label{eq:Vmax_scaling}
\end{equation}
For any chosen separable state $|\Psi_{\rm sep}\rangle$ and any intermediate time $s \in [0, t]$, the integrand in Eq.~\eqref{eq:the_dynamic_QFI_bound} is uniformly bounded from above by the global maximum $V_{\max}(N)$, namely, $\text{Var}_{|\Psi_{\rm sep}\rangle}[e^{iH_\lambda s} H_1 e^{-iH_\lambda s}] \leq V_{\max}(N)$. By the monotonicity of the square root on $[0, \infty)$, integrating over $s \in [0, t]$ yields
\begin{equation}
\begin{aligned}
\int_0^t ds \sqrt{\text{Var}_{|\Psi_{\rm sep}\rangle}\left[e^{iH_\lambda s} H_1 e^{-iH_\lambda s}\right]} \leq& \int_0^t ds \sqrt{V_{\max}(N)}\\
 =& t \sqrt{V_{\max}(N)}.
\label{eq:integral_Vmax}
\end{aligned}
\end{equation}
Squaring both sides of Eq.~\eqref{eq:integral_Vmax}, combining with Eq.~\eqref{eq:the_dynamic_QFI_bound}, and dividing by $t^2 > 0$ gives the state- and time-independent upper bound $\text{Var}_{|\Psi_{\rm sep}\rangle}[h_\lambda(t)] / t^2 \leq V_{\max}(N)$. Taking the joint maximum over all separable states $|\Psi_{\rm sep}\rangle$ and evolution time $t$ on the left-hand side preserves the inequality, leading to our central scaling relation:
\begin{equation}
\begin{aligned}
\max_{|\Psi_{\rm sep}\rangle, t} \left\{ \frac{\text{Var}_{|\Psi_{\rm sep}\rangle}[h_\lambda(t)]}{t^2} \right\} &\leq \max_{|\Psi_{\rm sep}\rangle, t} \left\{ \text{Var}_{|\Psi_{\rm sep}\rangle}\left[H_1(t) \right] \right\} \\
&\lesssim N^\alpha.
\end{aligned}
\label{eq:final_scaling_bound}
\end{equation}

\end{proof}

\begin{figure}
\includegraphics[width=0.5\textwidth]{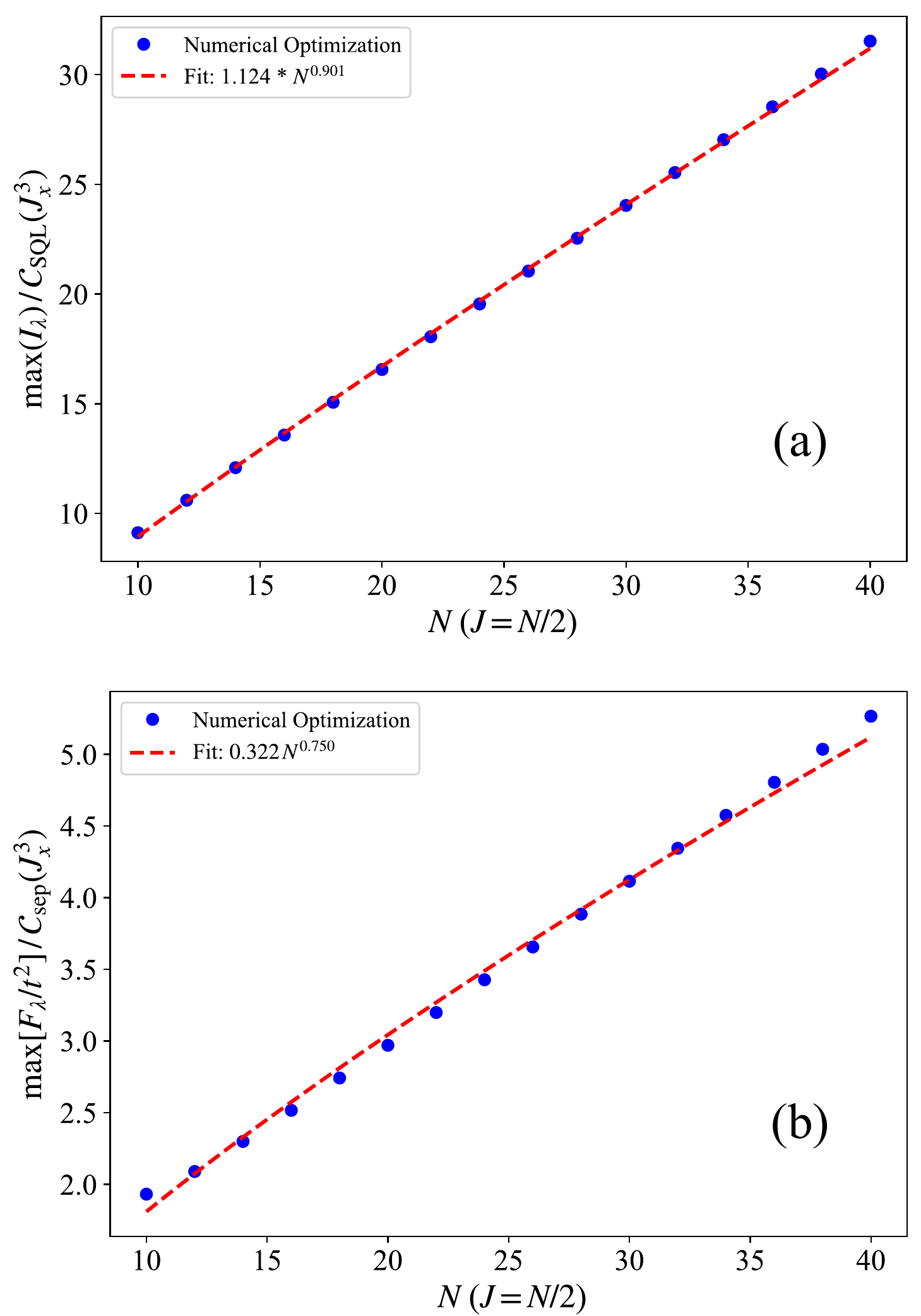}
\centering
\caption{\label{fig:no_go_example}Verification of the no-go theorem with $H_0=J_z^2$ and $H_1=J_x^3$. (a) Quantum enhancement of the two-step Ramsey sensing scheme. Here, we define $I_\lambda={\rm Var}_{|\Psi_{0}\rangle}[e^{iH_0 t}H_1e^{-iH_0 t}]$, then the numerical optimization result corresponds to the enhancement ratio in Eq.~(\ref{eq:theorem_2}), while the numerical fitting indicates the quantum enhanced scaling $\propto N^{0.9}$. (b) Enhancement ratio as a function of $N$ for the dynamic sensing scheme. Here, we define $F_\lambda=4\text{Var}_{|\Psi_0\rangle}[h_{\lambda=0}]$ and then $\max[F_\lambda/t^2]/\mathcal{C}_{\rm SQL}(J_x^3)$ corresponds to the enhancement ratio $\mathcal{R}$ as defined in Eq.~(\ref{eq:def_enhancement_ratio}). To remove the dependence on the even or odd of the particle number, we suppose $N$ is even.}
\end{figure}

As an application of the theorem, we now consider the example that $H_0=J_z^2$ and $H_1=J_x^3$, where $J_{\alpha=x,y,z}=\sum_{i=1}^N\sigma_i^\alpha$ represents the collective spin operator.
For this case, the generalized standard quantum limit can be calculated exactly as follows~\cite{imai2025metrological}:
\begin{equation}
\label{eq:Jx3_sql}
\begin{aligned}
\mathcal{C}_{\rm SQL}(H_1)= \frac{1}{216}(&9 N^5-18 N^4-120 N^3 -180 N^2\\
&-1020 N + c_1 + c_2 ),\\
\end{aligned}
\end{equation}
where $c_1=\frac{380 (164-71 N)}{3 (N-5) N+20}+ \frac{12800 (N-1)}{[3 (N-5) N+20]^2}-3084$, $c_2=3 \sqrt{\frac{N^2 [N(N c_3 -1440) + 480]^3}{(N-2) (N-1) [3 (N-5) N+20]^4}}$ and $c_3=3 N \{N [3 (N-9) N+128]-360\}+1720$.
We assume the probe state to be the spin coherent state $|\Psi_0\rangle=e^{i\phi J_z}e^{i\theta J_y}|J,J\rangle$.
For a fixed $N$, we numerically find the maximal value of $\text{Var}_{|\Psi_0\rangle}[e^{iH_0t}H_1 e^{-iH_0t}]$ by optimizing over $\theta$, $\phi$ and $t$.
Then, the maximal value divided by $\mathcal{C}_{\rm SQL}(H_1)$ as a function of $N$ is presented in Fig.~\ref{fig:no_go_example}(a).
It exhibits a linear scaling in $N$, indicating that the non-linear one-axis-twisting Hamiltonian $H_0=J_z^2$ can be employed to prepare the metrological useful entangled state which can be used as the probe state of the non-linear interferometer---governed by $H_1=J_x^3$---to surpass the generalized standard quantum limit.
It needs to be mentioned that not all entangled states are equally useful for quantum metrology~\cite{pezze2009entanglement}.
In fact, for $H_1=J_x^3$, we can calculate that $\mathcal{C}_{\rm HL}(H_1)=\frac{N^6}{16}$\cite{imai2025metrological}, and since Eq.~(\ref{eq:Jx3_sql}) indicates that $\mathcal{C}_{\rm SQL}(H_1)\propto N^5$ when $N\gg 1$, we conclude that the two-step Ramsey sensing scheme can achieve the generalized Heisenberg scaling.

%

Thus, according to our no-go theorem, the dynamic sensing scheme that employs the Hamiltonian $H_\lambda=J_z^2+\lambda J_x^3$ has the potential to surpass the generalized standard quantum limit with a separable state as the probe state.
We numerically calculate and plot the enhancement ratio defined in Eq.~(\ref{eq:def_enhancement_ratio}) as a function of $N$ in Fig.~\ref{fig:no_go_example}(b), where we have assumed $\lambda\rightarrow 0$ and the probe state is assumed as the spin coherent state.
It exhibits that the enhancement ratio scales $\propto N^{0.75}$, indicating that the quantum enhanced sensitivity is indeed achieved.

In Table~\ref{tab:table20}, we list the scaling behaviour of several non-linear Hamiltonians employed in the non-linear metrology or dynamic sensing schemes.
People may conjecture that the scaling behaviour corresponding to the non-linear metrology governed by $H_0$ may predict the scaling behaviour of the corresponding dynamic sensing scheme governed by $H_0+\lambda H_1$.
Namely, $\max\limits_{|\Psi_{\rm sep}\rangle}\{\text{Var}_{|\Psi_{\rm sep}\rangle}[H_0]\}\propto N^\alpha$ may indicate $\max\limits_{|\Psi_{\rm sep}\rangle,t}\left\{\frac{\Var_{|\Psi_{\rm sep}\rangle}[h_{\lambda}(t)]}{Nt^2}\right\}\propto N^{\alpha-1}$.
However, by observing Table~\ref{tab:table20}, we find that $H_0=\prod_{i=1}^N\sigma_i^z$ is the counter example.
This highlights the significance of our no-go theorem, which uses $\max\limits_{|\Psi_{\rm sep}\rangle,t}\left\{{\Var_{|\Psi_{\rm sep}\rangle}[\tilde{H}_1(t)]}\right\}$ as the criterion.

\subsection{Relation between the ground state overlapping scheme and the sudden quench scheme\label{sec:ground_sudden_relation}}

In Sec.~\ref{sec:review_sudden_quench}, we have reviewed the sudden quench scheme that utilizes quantum criticality in the quantum many-body system.
Here, we first consider the sudden quench scheme that not restricted to be around the critical point.
To be specific, the probe state $|\Psi_0(\lambda)\rangle$ is the ground state of the quantum many-body Hamiltonian $H(\lambda)$, and the parameter encoding is governed by the Hamiltonian $H(\lambda+\delta\lambda)$.
Thus, the QFI for the sudden quench scheme, to estimate $\delta\lambda$ when $\delta\lambda\rightarrow 0$ is as follows:
\begin{equation}
\label{eq:sudden_quench_general}
\begin{aligned}
F_{\delta\lambda=0}(t) = 16 \sum_{n \neq 0} &\sin^2 \left[ \frac{(E_n(\lambda)-E_0(\lambda)t}{2} \right]\\
&\times\frac{\abs{\langle{\Psi_n(\lambda)}|{\partial_\lambda H}({\lambda})|{\Psi_0(\lambda)\rangle}}^2}{[E_n(\lambda)-E_0(\lambda)]^2}.
\end{aligned}
\end{equation}
Clearly, Eq.~(\ref{eq:sudden_quench_critical}) is a special case with $\lambda=\lambda_c$.
Since $\sin^2{x}\leq 1$, and by observing the static QFI $F_\lambda^{(g)}$ for the ground state overlapping scheme in Eq.~(\ref{eq:groundstate_overlapping_qfi}), we obtain that the QFI for the sudden quench scheme is upper bounded by
\begin{equation}
\label{eq:sudden_quench_gs_overlapping}
F_{\delta\lambda=0}(t)\leq 4 F_\lambda^{(g)}\leq \frac{16}{\Delta(\lambda)}\text{Var}_{|\Psi_0(\lambda)\rangle}[\partial_\lambda H(\lambda)],
\end{equation}
where we have utilized Eq.~(\ref{eq:ground_state_overlapping_upper_bound}) for the second inequality.
Since the static QFI for the ground state overlapping scheme $F_\lambda^{(g)}$ is time-independent, this inequality indicates that for all evolution times, the QFI for the sudden quench scheme is upper bounded by four times the static QFI for the corresponding ground state overlapping scheme.

Since the sudden quench scheme is the non-equilibrium sensing protocol, we can define the enhancement ratio by optimizing over the evolution time as well.
In fact, the sudden quench scheme can be regarded as a special case of the dynamic sensing scheme, with the initial state chosen to be the ground state which may not be separable.
Particularly, the QFI for the sudden quench scheme in Eq.~(\ref{eq:sudden_quench_general}) can be rewritten as follows:
\begin{equation}
\begin{aligned}
F_{\delta\lambda=0}(t) = 4t^2 \sum_{n \neq 0} &\sinc^2 \left[ \frac{(E_n(\lambda)-E_0(\lambda)t}{2} \right]\\
&\times\abs{\langle{\Psi_n(\lambda)}|{\partial_\lambda H}({\lambda})|{\Psi_0(\lambda)\rangle}}^2,
\end{aligned}
\end{equation}
where the sinc function $\sinc{x}= \frac{\sin{x}}{x}$ for $x\neq 0$, and $\sinc{0}=1$.
By applying the property of the sinc function, $\sinc^2{x}\leq 1$, we obtain the upper bound for the QFI of the sudden quench scheme as follows:
\begin{equation}
\label{eq:sudden_quench_upper_bound_general}
F_{\delta\lambda=0}(t)\leq 4t^2\text{Var}_{|\Psi_0(\lambda)\rangle}[\partial_\lambda H(\lambda)].
\end{equation}
This indicates that the QFI of the sudden quench scheme is upper bounded by the fluctuation of the parameter derivative of the Hamiltonian.
Remarkably, Eq.~(\ref{eq:sudden_quench_upper_bound_general}) can be regarded as a special case of the inequality in Eq.~(\ref{eq:dynamic_QFI_bound}), where the probe state is chosen to be the ground state of $H_0$.
In fact, $\text{Var}_{|\Psi_0(\lambda)\rangle}[\partial_\lambda H(\lambda)]$ can also be optimized over $\lambda$, and it may exhibit extensive scaling near the critical point $\lambda_c$.
Specifically, when approaching the critical point, the energy gap $\Delta(\lambda_c)$ becomes vanishingly small, the upper bound in Eq.~(\ref{eq:sudden_quench_upper_bound_general}) is much tighter than the upper bound in Eq.~(\ref{eq:sudden_quench_gs_overlapping}).
Furthermore, when the quantum many-body Hamiltonian has the form $H(\lambda)=H_0+\lambda H_1$, we can also define the enhancement ratio for the sudden quench scheme as follows:
\begin{equation}
\label{eq:enhancement_ratio_sudden_quench}
\mathcal{R}_{\rm quench}=\max_t\left\{\frac{F_{\delta\lambda=0}(t)}{t^2\mathcal{C}_{\rm SQL}(H_1)}\right\}=\frac{\text{Var}_{|\Psi_0(\lambda)\rangle}[\partial_\lambda H(\lambda)]}{\mathcal{C}_{\rm SQL}(H_1)}.
\end{equation}
If $\mathcal{R}_{\rm quench}\propto N^\alpha$ with $\alpha>0$, then we can say that the sudden quench scheme can achieve the quantum enhanced scaling.
In the next section, we will investigate the criticality enhancement of the sudden quench scheme by investigating various examples.

\section{Revisit criticality-based metrology}

The transverse field Ising model (TFIM)~\cite{pfeuty1970one}, the Lipkin-Meshkov-Glick (LMG) model~\cite{lipkin1965validity} and the XXZ spin chain~\cite{rams2018at} are the paradigmatic models to research quantum phase transition.
In this section, by carefully investigating these models for quantum metrology, we will clarify the role of criticality that played in the quantum enhancement.
Since the QFI for non-equilibrium sensing schemes has an explicit dependence on the evolution time $t$, here we focus on the investigation of the non-equilibrium sensing scheme to equally taking time as the physical resource.
Different from previous researches, here to study the role of the criticality plays in the dynamic sensing scheme, we restrict the initial state to be separable states, to exclude the effect from the entanglement in the probe state.
The main result of the investigation on these models is as follows.
When the initial state is restricted to be separable states, although both the LMG model and the TFIM exhibit quantum phase transition, only the LMG model can exhibit quantum-enhanced sensitivity when taking the evolution time explicitly into account.
Furthermore, for the LMG model, analytically and numerically, we show that away from the critical point, the general dynamic sensing scheme can also achieve the quantum enhanced sensitivity, or the ultimate sensitivity of the dynamic sensing scheme.
These facts indicate that the entanglement in the ground state near the critical point is crucial to achieve the quantum-enhanced sensitivity.
Meanwhile, the non-linearity in $H_0$ plays the crucial role for the quantum enhancement in dynamic sensing schemes.
In the following, we will give detailed investigations on these models.

\subsection{Example: LMG model\label{sec:example_lmg}}
We employ the LMG model to implement the criticality-based metrology~\cite{salvatori2014quantum}.
The Hamiltonian of the LMG model is as follows~\cite{ma2009fisher}:
\begin{equation*}
H_{\rm LMG}(\lambda)=-\frac{1}{N}\sum_{1\leq i<j\leq N}(\sigma_i^x\sigma_j^x+\gamma \sigma_i^y\sigma_j^y)-\lambda \sum_{j=1}^N\sigma_j^z,
\end{equation*}
where $\gamma$ represents the coupling anisotropy.
Using the collective spin operator, $J_\alpha=\sum_{j=1}^N\frac{\sigma_j^\alpha}{2}$, it can be represented as
\begin{equation}
H_{\rm LMG}(\lambda)=-\frac{2}{N}(J_x^2+\gamma J_y^2)-2\lambda J_z.
\end{equation}
Here, for simplicity we consider $\gamma=0$.
For convenience, up to a global rotation, rescale and utilizing the symmetry of the system, the LMG Hamiltonian can be represented as follows:
\begin{equation}
\label{eq:lmg_hamiltonian_simple}
H(\lambda)=-\frac{1}{2J}J_z^2+ \lambda J_x.
\end{equation}
When $J=N/2\rightarrow\infty$, the LMG model exhibits a second-order quantum phase transition at $\lambda=\lambda_0=1$.
When $\lambda<\lambda_0$, the system is in the ferromagnetic phase, while when $\lambda>\lambda_0$, the system is in the paramagnetic phase.

\subsubsection{Ground state overlapping scheme and sudden quench scheme\label{sec:lmg_sudden_quench}}



\begin{figure}
\includegraphics[width=0.5\textwidth]{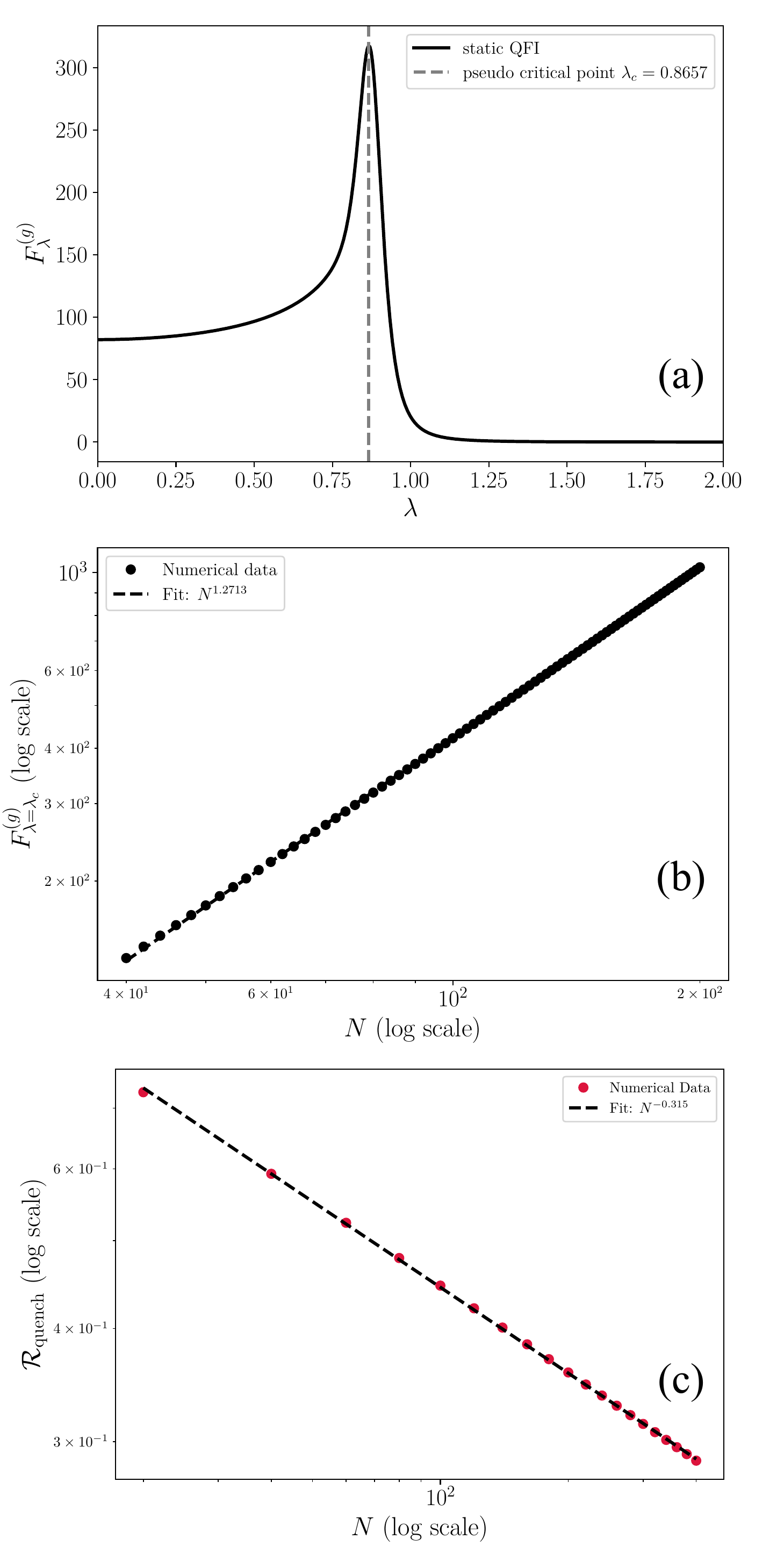}
\centering
\caption{\label{fig:lmg_static_sensing}Ground state overlapping scheme and sudden quench scheme implemented by the LMG model. (a) Static QFI $F_\lambda^{(g)}$ for the ground state overlapping as a function of the control parameter $\lambda$. The static QFI $F_\lambda^{(g)}$ is numerically calculated using Eq.~(\ref{eq:LMG_static_qfi}) for $N=80$. For a finite-size system, the pseudo critical point corresponds to the peak value of $F_\lambda^{(g)}$. (b)Scaling behaviour of the static QFI at the pseudo critical point $F_{\lambda=\lambda_c}^{(g)}$ with respect to the system size. The numerical fitting shows that $F_{\lambda=\lambda_c}^{(g)}\propto N^\alpha$, with the scaling exponent $\alpha=1.2713$. (c)Enhancement ratio $\mathcal{R}_{\rm quench}$ for the sudden quench scheme as a function of the system size $N$. The numerical fitting indicates that $\mathcal{R}_{\rm quench}\propto N^\alpha$ with $\alpha=-0.315$.}
\end{figure}

The eigenstates and eigenvalues of $H(\lambda)$ in Eq.~(\ref{eq:lmg_hamiltonian_simple}) satisfies $H(\lambda) |\Psi_n(\lambda)\rangle=E_n(\lambda)|\Psi_n(\lambda)\rangle$.
For the equilibrium sensing scheme using ground state overlapping, we want to estimate $\lambda$ from the parameter-dependent ground state $|\Psi_0(\lambda)\rangle$.
Using the formula in Eq.~(\ref{eq:groundstate_overlapping_qfi}) and taking $H_0=-\frac{1}{2J}J_z^2$ and $H_1=J_x$ for the LMG model, we obtain the static QFI for the ground state overlapping scheme as follows:
\begin{equation}
\label{eq:LMG_static_qfi}
F_\lambda^{(g)} = 4 \sum_{m \neq 0} \frac{|\langle \Psi_m | J_x | \Psi_0 \rangle|^2}{(E_m - E_0)^2}.
\end{equation}
The static QFI is four times the fidelity susceptibility that corresponds to the ground state, $F_\lambda^{(g)}=4\chi_F(\lambda)$.
In Fig.~\ref{fig:lmg_static_sensing}(a), we plot the static QFI $F_\lambda^{(g)}$ as a function of the parameter $\lambda$ for a finite-size system with $N=40$.
It exhibits that, the static QFI shows an abrupt change at the specific value $\lambda_c<1$, namely below the critical point $\lambda_0$ at the thermodynamic limit.
Thus, we define $\lambda_c(N)$ as the pseudo-critical point for the finite-size system.
The abrupt change of the static QFI (or the fidelity susceptibility) near the critical point is the intuition of the ground state overlapping scheme for the criticality-based metrology.

Next, in Fig.~\ref{fig:lmg_static_sensing}(b), we plot the scaling behaviour of the static QFI with respect to the system size at the pseudo-critical point, $F_{\lambda=\lambda_c}^{(g)}\propto N^\alpha$.
The numerical fit yields a scaling exponent that $\alpha\approx 1.30$, indicating a scaling behaviour that surpasses the standard quantum limit.
At thermodynamic limit ($J\gg 1$), the critical point is $\lambda_c=\lambda_0=1$ and we can analytically analyse the scaling behaviour.
The scaling of the gap $\Delta = E_1(\lambda_c)-E_0(\lambda_c)$ with the system size $J$ is well-known in the literature~\cite{susuel2005continuous}: $\Delta \sim J^{-1/3}$.
Meanwhile, at the critical point, the matrix element scales as: $|\langle \Psi_1 | J_x | \Psi_0 \rangle|^2 \sim J^{2/3}$.
Substituting these scaling relations into Eq.~(\ref{eq:LMG_static_qfi}) and considering only the leading contribution from $m=1$, we obtain $F_{\lambda_c} \sim  J^{4/3}$.
This is in consistent with the numerical result, and the slight deviation is due to finite-size effects (as $J$ increases, the exponent converges closer to $1.33$).
Thus, the ground state overlapping scheme employing the LMG model exhibits critical quantum metrology advantages when the evolution time is not taken into account as physical resource.


Next, we consider the sudden quench scheme, which takes into account the evolution time explicitly.
As discussed in Sec.~\ref{sec:review_sudden_quench}, we can calculate the enhancement ratio for the sudden quench scheme in Eq.~(\ref{eq:enhancement_ratio_sudden_quench}) to distinguish the criticality enhancement.
Specifically, we plot the enhancement ratio at the pseudo-critical point, $\mathcal{R}_{\rm quench}=\frac{4}{N}\text{Var}_{|\Psi_0(\lambda_c)\rangle}[J_x]$, as a function of $N$ in Fig.~\ref{fig:lmg_static_sensing}(c).
It exhibits that the enhancement ratio scales as $\sim N^{-0.315}$, which is in accordance with the analytic analysis when $J=N/2\gg 1$ that $\text{Var}_{|\Psi_0(\lambda_c)\rangle}[J_x]\propto N^{\frac{2}{3}}$.
Thus, it indicates that the sudden quench scheme at the critical point using the LMG model results in a sub-shot-noise scaling.
By contrast, the enhancement ratio of the sudden quench scheme when $\lambda\rightarrow 0$ can be calculated as $\mathcal{R}_{\rm quench}\propto N^0$, indicating the standard quantum limit.
Therefore, for the sudden quench scheme, the sensitivity operating at $\lambda=0$ performs better than the sensitivity operating at the phase transition point, and the criticality cannot play the role to enhance the overall sensitivity.

\subsubsection{Dynamic framework for the criticality-based metrology}

\begin{figure*}
\includegraphics[width=0.95\textwidth]{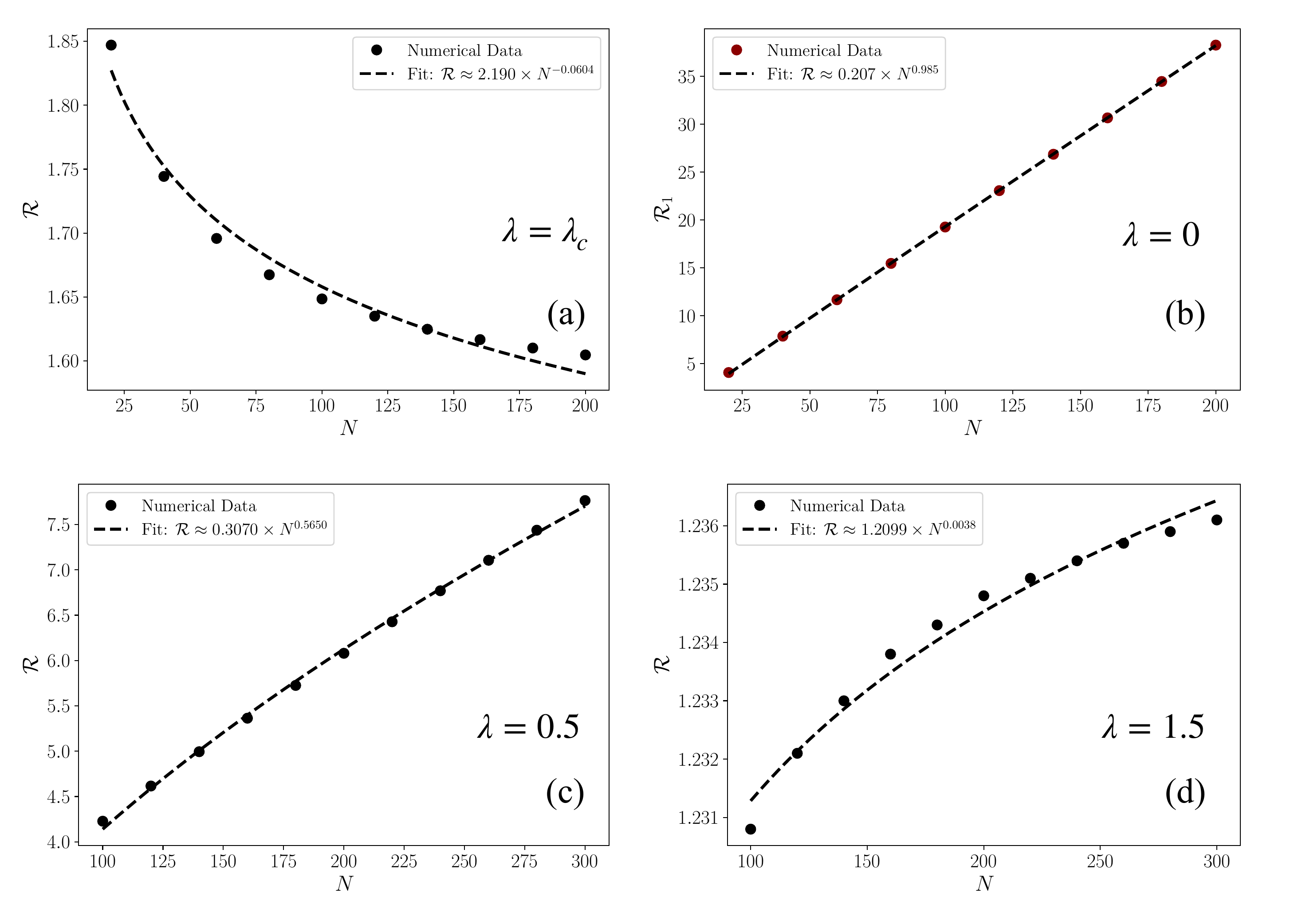}
\centering
\caption{\label{fig:lmg_dynamic}Dynamic sensing scheme implemented by the LMG model. (a) Enhancement ratio $R$ as a function of the system size for the criticality-based dynamic sensing framework. The Hamiltonian to encode the parameter $H(\lambda_c)$ is prepared at the pseudo critical point. (b) Enhancement ratio $\mathcal{R}_1$ as a function of the system size for the dynamic sensing scheme with $\lambda\rightarrow 0$. The numerical fitting indicates that $\mathcal{R}_1\propto N^\alpha$ with $\alpha=0.985$. (c) Enhancement ratio $\mathcal{R}$ as a function of the system size for the dynamic sensing scheme with $\lambda=0.5$. (d) Enhancement ratio $\mathcal{R}$ as a function of the system size for the dynamic sensing scheme with $\lambda=1.5$.}
\end{figure*}

As discussed in Sec.~\ref{sec:review_dynamic_critical}, to implement the dynamic sensing scheme that utilizes the quantum criticality, we encode the parameter via the evolution governed by the Hamiltonian which is prepared around the critical point, while the initial probe state is restricted to be the separable state.
Specifically, for the LMG model, to exclude the entanglement in the initial state, we restrict the probe state to be the general spin coherent state $|\Psi_0\rangle=e^{i\phi J_z}e^{i\theta J_y}|J,J\rangle$.
According to Sec.~\ref{sec:no_go_theorem}, to quantify the genuine enhancement from the dynamic sensing scheme, we need to calculate the enhancement ratio as defined in Eq.~({\ref{eq:def_enhancement_ratio}).
Here, for the LMG model with $H_0=-\frac{1}{2J}J_z^2$ and $H_1=J_x$, the enhancement ratio at the pseudo-critical point for a finite-size system is defined as
\begin{equation}
\label{eq:enhancement_ratio_LMG}
\mathcal{R}=\frac{1}{N}\max_{\theta,\phi,t}\left\{\frac{1}{t^2}\text{Var}_{|\Psi_0\rangle}[h_{\lambda=\lambda_c}(t)]\right\},
\end{equation}
with the transformed local generator defined as $h_{\lambda=\lambda_c}(t)=\int_0^t e^{iH(\lambda_c)s}J_xe^{-iH(\lambda_c)s}ds$.
We plot the enhancement ratio $\mathcal{R}$ as a function of the system size $N$ in Fig.~\ref{fig:lmg_dynamic}(a).
The figure shows that, the enhancement ratio scales as $\mathcal{R}\propto N^\alpha$, with $\alpha\sim 0$, indicating that the dynamic framework for the criticality-based metrology cannot provide the genuine quantum-enhanced sensitivity (the quantum-enhanced scaling).

Ref.~\cite{chu2021dynamic} investigated the dynamic framework for criticality-based sensing implemented by the LMG model.
By mapping the LMG Hamiltonian using the Holstein-Primakoff transformation and assuming the regime of low excitation, Ref.~\cite{chu2021dynamic} argued that the QFI becomes divergent at the critical point, indicating the quantum enhancement from the criticality.
Instead of analysing the dynamic QFI as in Ref.~\cite{chu2021dynamic}, we analyse the enhancement ratio as represented in Eq.~(\ref{eq:enhancement_ratio_LMG}) to better capture the metrological gain compared to the conventional interferometry scheme.
However, our calculation without making any approximations indicates that the criticality of the LMG model cannot provide genuine quantum-enhanced sensitivity.
Particularly, in our calculation, the initial probe state is strictly restricted to be separable states, while there are no such restrictions in Ref.~\cite{chu2021dynamic} to exclude the entanglement in the initial state.
Thus, the observed enhancement in the sensitivity should be attributed to the entangled probe state.

\subsubsection{Two-step Ramsey sensing scheme and general dynamic sensing scheme\label{sec:LMG_dynamic_sensing_re}}

According to the discussion in Sec.~\ref{sec:relation_ramsey_dynamic} and the no-go theorem in Sec.~\ref{sec:no_go_theorem}, to investigate the general dynamic sensing scheme, we first consider the two-step Ramsey sensing scheme that corresponds to the LMG Hamiltonian.
Specifically, to apply the no-go theorem, we need to determine the scaling relation as presented in Eq.~(\ref{eq:theorem_2}).
With the LMG Hamiltonian in Eq.~(\ref{eq:lmg_hamiltonian_simple}), we have $H_0=-\frac{1}{2J}J_z^2$ and $H_1=J_x$.
Thus, $\mathcal{C}_{\rm SQL}(H_1)=\max_{|\Psi_{\rm sep}\rangle}\{\text{Var}_{|\Psi_{\rm sep}\rangle}[J_x]\}=N$.
For simplicity, we consider a specific probe state $|\Psi_0\rangle=e^{i\frac{\pi}{2}J_y}|J,J\rangle$, which is a separable state.
Then, we need to determine $\text{Var}_{|\Psi_0\rangle}[e^{iH_0t}H_1 e^{-iH_0t}]=\text{Var}_{|\Psi_0\rangle}[e^{-iJ_z^2t/(2J)}J_x e^{iJ_z^2t/(2J)}]$.
Utilizing the relation that $e^{i \alpha J_z^2} J_+ e^{-i \alpha J_z^2} = J_+ e^{-i \alpha(2J_z + 1)}$ and $e^{i \alpha J_z^2} J_- e^{-i \alpha J_z^2} = J_- e^{i \alpha(2J_z - 1)}$ with $J_{\pm}=J_x\pm iJ_y$, we obtain
\begin{equation}
\label{eq:H1t_lmg}
e^{iH_0t}H_1 e^{-iH_0t}=\frac{1}{2}e^{i\frac{t}{2J}}(e^{-i\frac{t}{J}J_z}J_++e^{i\frac{t}{J}J_z}J_-).
\end{equation}
Particularly, with the specific state preparation time $t=\pi J$ and assuming $N$ is even, we obtain
\begin{equation}
\label{eq:lmg_two_step_specific}
\frac{1}{\mathcal{C}_{\rm SQL}(H_1)}\left\{{\rm Var}_{|\Psi_0\rangle}[e^{iH_0 t}H_1e^{-iH_0 t}]\right\}= \frac{N}{4}.
\end{equation}
The left hand side of Eq.~(\ref{eq:theorem_2}) corresponds to the maximization over all possible separable states and state preparation times, thus, the scaling exponent $\beta_0$ in Eq.~(\ref{eq:theorem_2}) satisfies $\beta_0\geq 1$.
Meanwhile, since $\mathcal{C}_{\rm HL}(J_x)=N^2/4$, we obtain that $\beta_0=1$.
Therefore, it indicates that the two-step Ramsey sensing scheme that utilizes the separable state $|\Psi_0\rangle=e^{i\frac{\pi}{2}J_y}|J,J\rangle$ as the probe state, and with the preparation time $t=\pi J$, can lead to the ultimate Heisenberg scaling for the linear interferometry governed by $H_1$.
Alternatively, it corresponds to preparing the entangled state as the input state for the linear interferometry using one-axis-twisting Hamiltonian~\cite{ma2011quantum}.

%


Since the two-step Ramsey sensing scheme using the one-axis-twisting Hamiltonian~\cite{ma2011quantum} to prepare the entangled state exhibits the Heisenberg scaling, the no-go theorem that we have discussed in Sec.~\ref{sec:no_go_theorem} predicts that the dynamic sensing scheme that employs the LMG Hamiltonian has the potential to achieve the quantum-enhanced sensitivity as well.
In the following, we will calculate the corresponding dynamic sensing scheme when $\lambda\rightarrow 0$, to show that genuine quantum-enhanced scaling can indeed be achieved.

For the dynamic sensing scheme, we choose the same probe state as the above two-step Ramsey sensing scheme, namely the probe state is $|\Psi_0\rangle=e^{i\frac{\pi}{2}J_y}|J,J\rangle$.
According to Eq.~(\ref{eq:tlg_expansion}) and Eq.~(\ref{eq:tlg_expansion_orders}), when $\lambda\rightarrow 0$, the transformed local generator $h_{\lambda=0}(t)=\int_0^t e^{iH_0 s}H_1 e^{-iH_0 s}ds$, with $H_0=-\frac{1}{2J}J_z^2$ and $H_1=J_x$ for the LMG model.
Utilizing the analytic result in Eq.~(\ref{eq:H1t_lmg}), we obtain the analytic expression for the transformed local generator as follows:
\begin{equation}
\label{eq:tlg_LMG_zero}
h_{\lambda=0} (t)= \frac{t}{2} \left[ J_+ e^{-i \frac{t}{4J}(2J_z+1)} \text{sinc}\left(\frac{t(2J_z+1)}{4J}\right) + \text{h.c.} \right].
\end{equation}
Thus, the dynamic QFI is $F_{\lambda=0}(t)=4\text{Var}_{|\Psi_0\rangle}[h_{\lambda=0}(t)]= 4(\langle h_\lambda^2 \rangle-\langle h_\lambda \rangle^2)$.
We project $|\Psi_0\rangle$ onto the standard Dicke basis $|J,M\rangle$ using the Wigner $d$-matrix elements as $|\Psi_0\rangle = \sum_{M=-J}^J c_M |J,M\rangle$, where the binomial coefficients for $|\Psi_0\rangle=e^{i\frac{\pi}{2}J_y}|J,J\rangle$ are given by $c_M = \frac{1}{2^J} \sqrt{\binom{2J}{J+M}}$.
Using the formula for the general coherent state presented in Appendix~\ref{sec:dynamic_qfi_lmg}, we obtain the first moment and second moment expressed as the explicit time integral as follows:
\begin{equation}
\begin{aligned}
\langle h_\lambda \rangle &\equiv\langle\Psi_0|h_{\lambda=0}(t)|\Psi_0\rangle = J \int_0^t \left( \cos \frac{s}{2J} \right)^{2J-1} \dd{s},\\
    \langle h_\lambda^2 \rangle &= \int_0^t \int_0^t \Bigg[ \frac{J(2J-1)}{4} \cos\left(\frac{s_1-s_2}{2J}\right) \cos^{2J-2}\left(\frac{s_1+s_2}{2J}\right) \nonumber \\
    &\quad + \frac{J(2J+1)}{4} \cos^{2J-1}\left(\frac{s_1-s_2}{2J}\right) \Bigg] \dd{s_1} \dd{s_2}.
\end{aligned}
\end{equation}
For this case, we can define a loose version of the enhancement ratio in Eq.~(\ref{eq:def_enhancement_ratio}) as follows:
\begin{equation}
\label{eq:enhancement_ratio_LMG}
\mathcal{R}_1=\frac{1}{\mathcal{C}_\text{SQL}(H_1)}\max_{t}\left\{\frac{1}{t^2}{\text{Var}_{|\Psi_0\rangle}[h_\lambda(t)]}\right\},
\end{equation}
namely the maximization is only optimized over the evolution time $t$, and obviously $\mathcal{R}\geq \mathcal{R}_1$.
In Appendix~\ref{sec:asymptotic_scaling}, we analytically proves that when $J=N/2\gg 1$, the enhancement ratio $\mathcal{R}_1\propto N$.
Numerically, we plot $\mathcal{R}_1$ as a function of $N$ in Fig.~\ref{fig:lmg_dynamic}(b).
The figure illustrates that the enhancement ratio scales with the system size as $\mathcal{R}_1\propto N^\alpha$, with $\alpha\approx 1$, indicating that the Heisenberg scaling is achieved.
Since $\lambda=0$ is clearly not the phase transition point of the LMG model, it indicates that the dynamic sensing scheme can achieve the ultimate quantum enhanced sensitivity limit away from the critical point.

The above investigation indicates that, by calculating the dynamic QFI when $\lambda\rightarrow 0$, the enhancement ratio $\mathcal{R}\propto N$ indicates that the Heisenberg scaling can be achieved.
However, in practical experiments, we are always interested in the sensitivity or the signal-to-noise ratio attained by practical measurements.
For the LMG model, the most natural measurement is the measurement on collective spin operators.
Specifically, here we make measurement on the evolved state $|\Psi(t)\rangle=e^{-iH(\lambda)t}|\Psi_0\rangle$ by measuring the collective spin operator $J_n=\mathbf{n}\cdot\mathbf{J}$.
Thus, the corresponding signal-to-noise ratio is
\begin{equation}
{\rm SNR}=\frac{\left|\frac{\partial\langle\Psi(t)|J_n|\Psi(t)\rangle}{\partial \lambda}\right|^2}{\langle\Psi(t)|J_n^2|\Psi(t)\rangle-\langle\Psi(t)|J_n|\Psi(t)\rangle^2},
\end{equation}
and we denote the signal-to-noise ratio when $\lambda\rightarrow 0$ as ${\rm SNR}|_{\lambda=0}$.
Again, we restrict the probe state to be the coherent spin state $|\Psi_0\rangle=e^{-i\phi J_z}e^{-i\theta J_y}|J,J\rangle$.
We define the enhancement ratio for the collective spin measurement as follows:
\begin{equation}
\mathcal{C}_{\rm max}=\max_{\theta,\phi,\mathbf{n},t}\left\{\frac{{\rm SNR}|_{\lambda=0}}{Nt^2}\right\}.
\end{equation}
Meanwhile, a loose version of the enhancement ratio $\mathcal{C}_0$ can be defined if we make the optimization over only the direction $\mathbf{n}$ and $t$ with a specific coherent spin state as the probe state.
Obviously, we have $\mathcal{C}_{\rm max}\geq \mathcal{C}_0$.
Now, we choose the specific coherent spin state $|\Psi_0\rangle=e^{-i\frac{\pi}{2}J_z}e^{-i\frac{\pi}{2}J_y}|J,J\rangle$ as the probe state.
We plot the scaling behaviour of $\mathcal{C}_0$ with respect to $N$ in Fig.~\ref{fig:lmg_dynamic_sensing_SNR} and the numerical result shows that $\mathcal{C}_0\propto N^{\alpha}$, with $\alpha\approx 0.628$.
This indicates that quantum-enhanced sensitivity can be achieved by measuring the collective spin operator in the dynamic sensing scheme.
Furthermore, we make analytic investigation when $N\gg 1$, and it predicts the asymptotic scaling that $\mathcal{C}_0(N)\propto N^{2/3}$, which agrees well with the numerical calculation.

\begin{figure}
\includegraphics[width=0.5\textwidth]{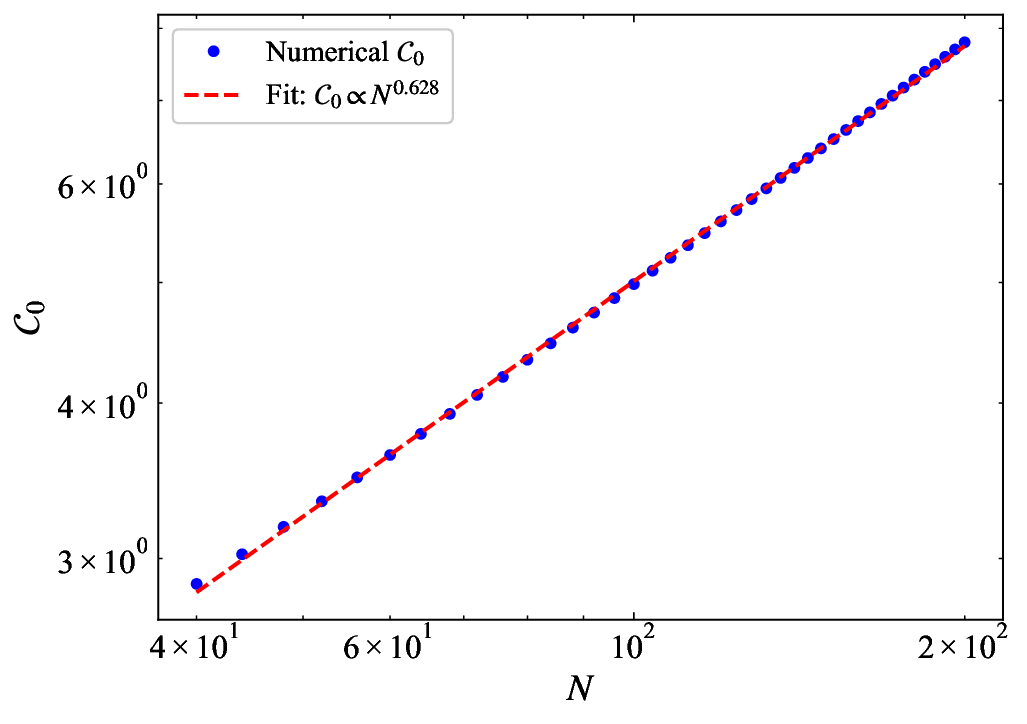}
\centering
\caption{\label{fig:lmg_dynamic_sensing_SNR}Scaling behaviour of enhancement ratio for the collective spin measurement with respect to system size for the dynamic sensing scheme with $\lambda\rightarrow 0$.}
\end{figure}


Apart from investigating the dynamic sensing scheme when $\lambda\rightarrow 0$ and $\lambda=\lambda_c$, we also investigate the general dynamic sensing scheme with the Hamiltonian prepared in the symmetry-broken ferromagnetic phase ($\lambda=0.5$) and in the symmetric paramagnetic phase ($\lambda=1.5$).
For these two cases, we choose the general spin coherent state $|\Psi_0\rangle=e^{i\phi J_z}e^{i\theta J_y}|J,J\rangle$ as the probe state, and the enhancement ratio is defined in Eq.~(\ref{eq:enhancement_ratio_LMG}), except with the general $h_\lambda(t)$ in the variance.
In Fig.~\ref{fig:lmg_dynamic}(c), we plot the enhancement ratio as a function of the system size for $\lambda=0.5$.
The scaling behaviour shows that $\mathcal{R}\propto N^\alpha$, with $\alpha>0$, indicating that genuine quantum-enhanced scaling is achieved.
Meanwhile, we plot the enhancement ratio as a function of the system size for $\lambda=1.5$ in Fig.~\ref{fig:lmg_dynamic}(d).
By contrast, the scaling behaviour $\mathcal{R}\propto N^\alpha$ with $\alpha\approx 0$ for this case, indicating that the quantum enhancement vanishes when the Hamiltonian is prepared in the symmetric phase.

\begin{figure}
\includegraphics[width=0.5\textwidth]{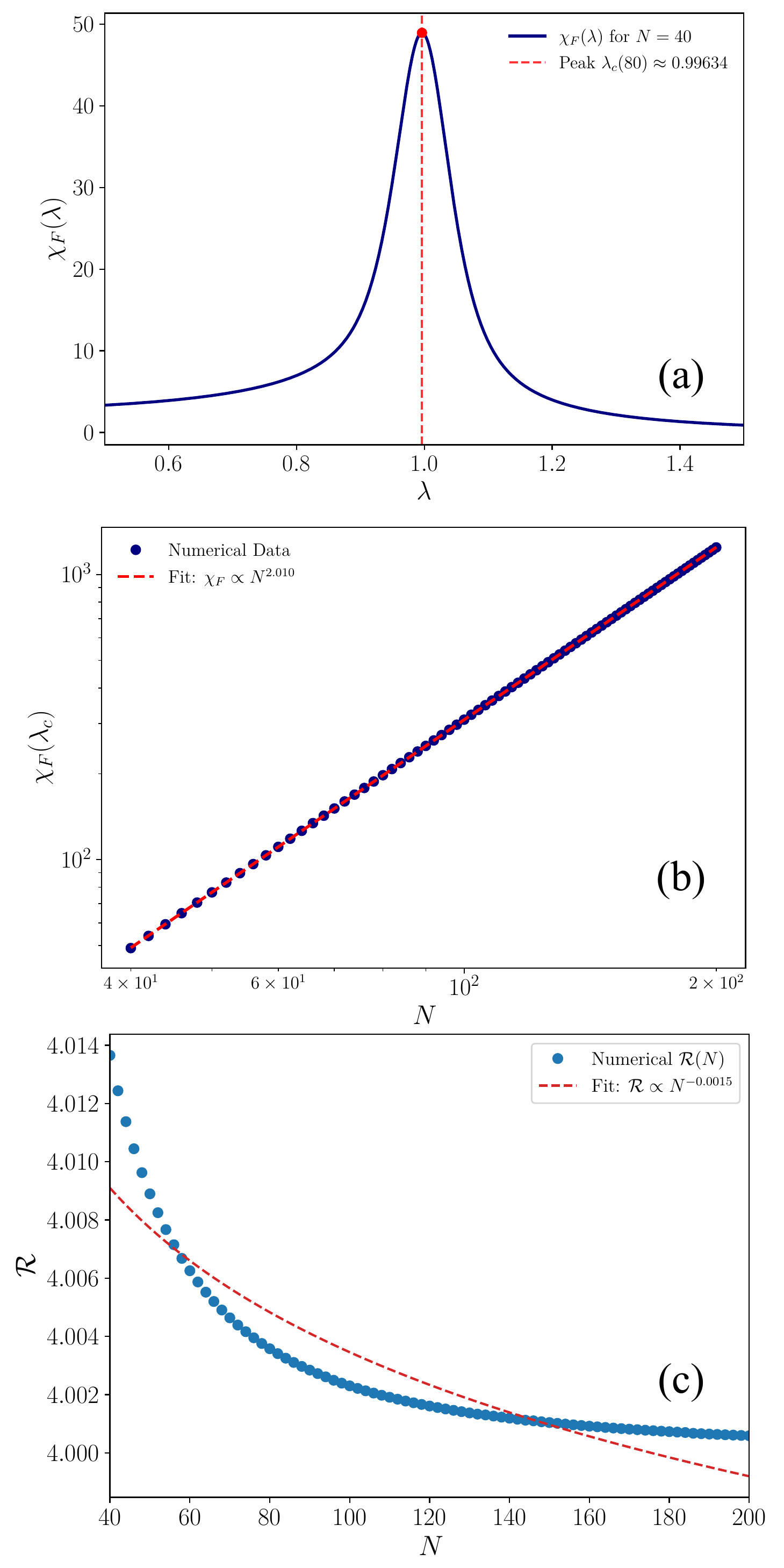}
\centering
\caption{\label{fig:the_tfim_static_sensing}Ground state overlapping scheme and sudden quench scheme implemented by the TFIM. (a) Fidelity susceptibility corresponding to the ground state of the transverse field Ising model as a function of the driving parameter. (b) Scaling behaviour of fidelity susceptibility at the pseudo-critical point scales with respect to the system size. (c) Scaling behaviour of enhancement ratio for the sudden quench scheme at the pseudo-critical with respect to the system size.}
\end{figure}

\subsection{Example: transverse field Ising model}
The TFIM is the paradigm model that exhibits quantum phase transition.
Particularly, the criticality of the TFIM has been widely investigated to realize the quantum enhanced metrology~\cite{skotiniotis2015quantum,shi2024universal,montenegro2025quantum}.
The parameter-dependent Hamiltonian of the TFIM is as follows:
\begin{equation}
\label{eq:tfim_hamiltonian}
H(\lambda)=-\sum_{i=1}^N\sigma_i^z\sigma_{i+1}^z-\lambda\sum_{i=1}^N\sigma_i^x,
\end{equation}
with the periodic boundary condition that $\sigma_{N+1}^z=\sigma_1^z$.
At the thermodynamic limit $N\gg 1$, the quantum phase transition occurs at $\lambda=\lambda_0=1$.

\subsubsection{Ground state overlapping scheme and sudden quench scheme}

After making the Jordan-Wigner transformation, the Fourier transformation, and the Bogoliubov rotation, the static QFI corresponding to the ground state overlapping of the TFIM can be  analytically calculated as follows:
\begin{equation}
\label{eq:ising_fidelity_susceptibility}
F_\lambda^{(g)} = \frac{1}{4} \sum_{m=1}^{N/2} \frac{\sin^2 k_m}{(\lambda^2 - 2\lambda \cos k_m + 1)^2},
\end{equation}
where the allowed momenta are $k_m = \frac{(2m-1)\pi}{N}$.
In fact, this summation can be evaluated exactly via the residue theorem and we give details in Appendix~\ref{sec:tfim_fidelity_susceptibility}.
Specifically, when $\lambda=1$, $F_\lambda^{(g)} =\frac{N(N-1)}{32}$ when $N$ is even.
Using the analytic result in Eq.~(\ref{eq:ising_fidelity_susceptibility}), we plot the static QFI $F_\lambda^{(g)}$ or the fidelity susceptibility $\chi_F(\lambda_c)=\frac{1}{4}F_{\lambda=\lambda_c}^{(g)}$, as a function of the driving parameter for the TFIM in Fig.~\ref{fig:the_tfim_static_sensing}(a).
It exhibits that the static QFI shows a sharp peak at the phase transition point, and the corresponding $\lambda$ is denoted as the pseudo-critical point $\lambda_c$ for the finite system, the same as we have discussed in Sec.~\ref{sec:example_lmg}.
Then, we vary the system size and numerically determine the pseudo-critical point $\lambda_c$ for each fixed $N$.
We plot $F_{\lambda=\lambda_c}^{(g)}$ as a function of $N$ in Fig.~\ref{fig:the_tfim_static_sensing}(b).
The numerical fitting indicates that $F_{\lambda=\lambda_c}^{(g)}$ scales extensively as $\sim N^2$. 
This quadratic scaling characterizes the transverse-field Ising universality class, consistent with the critical exponent scaling relation $\chi_F(\lambda_c)\propto N^{2/d\nu}$, where the spatial dimension $d=1$ and the correlation length exponent $\nu=1$.
Therefore, it indicates that the Heisenberg scaling can be achieved for the ground state overlapping scheme using the TFIM.

Now, we consider the sudden quench scheme implemented by the TFIM.
With $H_0=-\sum_{i=1}^N\sigma_i^z\sigma_{i+1}^z$ and $H_1=-\sum_{i=1}^N\sigma_i^x$, according to Eq.~(\ref{eq:sudden_quench_upper_bound_general}), the enhancement ratio for the sudden quench scheme at the phase transition point is 
\begin{equation}
\mathcal{R}_{\rm quench}=\frac{4}{N}\text{Var}_{|\Psi_0(\lambda)\rangle}\left[\sum_{i=1}^N\sigma_i^x\right].
\end{equation}
When the system size is finite, the enhancement ratio for the sudden quench scheme can be calculated as follows:
\begin{equation}
\label{eq:sudden_quench_bound_tfim}
\mathcal{R}_{\rm quench} =\frac{4}{N} \sum_{m=1}^{N/2} \frac{4\sin^2 k_m}{1 + \lambda^2 - 2\lambda \cos k_m},
\end{equation}
with $k_m = \frac{(2m-1)\pi}{N}$.
When approaching the thermodynamic limit with $N\gg 1$, we can obtain the enhancement ratio  as follows:
\begin{equation}
\mathcal{R}_{\rm quench} = \frac{8}{\pi} \int_0^{\pi} \frac{\sin^2 k}{1 + \lambda^2 - 2\lambda \cos k} dk.
\end{equation}
For the ferromagnetic phase $\vert{}\lambda\vert{} < 1$, we can calculate that $\mathcal{R}_{\rm quench}=4$.
While for the paramagnetic phase $\vert{}\lambda\vert{} > 1$, we can calculate that $\mathcal{R}_{\rm quench}  = \frac{4}{\lambda^2}$.
Besides, at the quantum critical point $\lambda=1$, the enhancement ratio can also be determined exactly as $\mathcal{R}_{\rm quench}=4$.
Therefore, only the standard quantum limit can be achieved when the TFIM is employed to implement the sudden quench scheme.
For the finite-size system, we numerically investigate the scaling behaviour of the enhancement ratio using Eq.~(\ref{eq:sudden_quench_bound_tfim}) at the pseudo critical point $\lambda_c$.
In Fig.~\ref{fig:the_tfim_static_sensing}(c), we plot the sudden quench enhancement ratio as a function of the system size.
It exhibits that as the system size increases, the enhancement ratio approaches the constant, which is in consistent with the analytic analysis.
The scaling behaviour indicates that the sudden quench scheme that employs the TFIM can at most scales as the standard quantum limit.

%
%

Furthermore, Ref.~\cite{rams2018at} has argued the equivalence between the ground state overlapping scheme and the sudden quench scheme.
Based on our calculation for the TFIM, although the ground state overlapping scheme shows quantum-enhanced scaling with the system size at critical point, due to the equivalence with the sudden quench scheme which exhibits only standard quantum limit, when taken into account the duration time needed for the adiabatic evolution, the overall sensitivity of the ground state overlapping scheme will return to the standard quantum limit.
Furthermore, from the perspective of operator complexity, Ref.~\cite{shi2024universal} argued that for the dynamic sensing scheme implemented by the TFIM, if the eigenstate is used as the probe state, the ultimate sensitivity is bounded by the standard quantum limit.
Thus, these results are in consistence with our numerical calculations, namely, the enhancement from the criticality cannot emerge if we apply the ground state overlapping or sudden quench for the TFIM.
In Sec.~\ref{sec:general_sudden_quench}, we propose the generalized sudden quench scheme, which can exploit the criticality to achieve the genuine quantum enhancement.

\subsubsection{Dynamic sensing scheme using the TFIM\label{sec:dynamic_tfim}}
For the dynamic sensing scheme implemented by the TFIM Hamiltonian in Eq.~(\ref{eq:tfim_hamiltonian}), the corresponding transformed local generator $h_\lambda(t)=ie^{iH(\lambda)t}\frac{\partial}{\partial\lambda}e^{-iH(\lambda)t}$ can be determined analytically~\cite{skotiniotis2015quantum}.
After making the Jordan-Wigner transformation and the Fourier transformation, we present the exact analytic expression of $h_\lambda(t)$ in the fermionic basis in Appendix~\ref{sec:tfim_exact_tlg}.
However, although we can obtain the exact form of the transformed local generator, it is still difficult to analyse the dynamic QFI $F_\lambda(t)=4\text{Var}_{|\Psi_0\rangle}[h_\lambda(t)]$.
Especially when the probe state $|\Psi_0\rangle$ is restricted to be the separable state in the spin basis, which becomes a highly entangled form in the fermionic basis.

Nevertheless, we can analytically analyse the scaling behaviour of the dynamic QFI when $\lambda\rightarrow 0$.
For the dynamic sensing scheme using the TFIM, we denote $H_0=-\sum_{i=1}^N\sigma_i^z\sigma_{i+1}^z$ and $H_1=-\sum_{i=1}^N\sigma_i^x$.
According to the discussion in Sec.~\ref{sec:relation_ramsey_dynamic}, the dynamic QFI is upper bounded by the QFI of the corresponding two-step Ramsey sensing scheme, as presented by Eq.~(\ref{eq:dynamic_QFI_bound}).
For the TFIM, we can obtain that
\begin{equation}
\label{eq:heisenberg_H1_cluster}
\begin{aligned}
&e^{iH_0 t_0}H_1e^{-iH_0 t_0}\\
&=-\sum_{i=1}^N \left[ \cos^2(2t_0)\sigma_i^x - \sin^2(2t_0)\sigma_{i-1}^z \sigma_i^x \sigma_{i+1}^z\right.\\
&\quad\quad\quad\quad\left.+\frac{\sin(4t_0)}{2}\big(\sigma_{i-1}^z \sigma_i^y + \sigma_i^y \sigma_{i+1}^z\big) \right],
\end{aligned}
\end{equation}
with periodic boundary conditions $\sigma_N^z=\sigma_0^z$ and $\sigma_{N+1}^z = \sigma_1^z$.
Although it generates three-body cluster interactions, we can prove that for any separable initial state $|\Psi_{\mathrm{sep}}\rangle$ in the local spin basis, the maximum variance of the evolved generator $e^{iH_0 t_0}H_1e^{-iH_0 t_0}$ is strictly bounded by the standard quantum limit:
\begin{equation}
\label{eq:alpha_scaling_claim}
\max_{|\Psi_{\mathrm{sep}}\rangle,\, t_0} \left\{ \mathrm{Var}_{|\Psi_{\mathrm{sep}}\rangle}\!\left[e^{iH_0 t_0} H_1 e^{-iH_0 t_0}\right] \right\} \propto N. 
\end{equation}
The details of the proof can be found in Appendix~\ref{sec:proof_scaling_tfim}.
Thus, according to Eq.~(\ref{eq:dynamic_QFI_bound}) and the no-go theorem in Sec.~\ref{sec:no_go_theorem}, the dynamic QFI with $\lambda\rightarrow 0$ satisfies $F_{\lambda=0}(t)\lesssim Nt^2$, indicating that the standard quantum limit cannot be surpassed.

We now consider the dynamic sensing scheme with an arbitrary value of $\lambda$.
Specifically, using the operator growth method, as presented in Ref.~\cite{shi2024universal} and Appendix~\ref{sec:operator_growth}, the scaling behaviour for the TFIM satisfies
\begin{equation}
\max_{|\Psi_{\rm sep}\rangle, t} \left\{ \text{Var}_{|\Psi_{\rm sep}\rangle}\left[e^{iH_\lambda t} H_1 e^{-iH_\lambda t}\right] \right\} \propto N^\alpha,
\label{eq:TFI_alpha_1}
\end{equation}
with $\alpha=1$.
Consequently, substituting $\alpha = 1$ into Eq.~\eqref{eq:final_scaling_bound} and noting that the short-time limit $\lim_{t \to 0^+} \text{Var}_{|\Psi_{\rm sep}\rangle}[h_\lambda(t)]/t^2 = \text{Var}_{|\Psi_{\rm sep}\rangle}[H_1]$ saturates the linear lower bound, we obtain the exact asymptotic scaling
\begin{equation}
\max_{|\Psi_{\rm sep}\rangle, t} \left\{ \frac{F_\lambda(t)}{4t^2} \right\} = \max_{|\Psi_{\rm sep}\rangle, t} \left\{ \frac{\text{Var}_{|\Psi_{\rm sep}\rangle}[h_\lambda(t)]}{t^2} \right\} \propto N,
\label{eq:TFI_SNL_final}
\end{equation}
which indicates the enhancement ratio $\mathcal{R}\propto N^0$.
Therefore, despite the generation of multipartite entanglement during the unitary sensing dynamics, short-range Ising interactions cannot help to surpass the shot-noise limit ($\alpha = 1$) for any separable initial state~\cite{shi2024universal}.
Particularly, the scaling behaviour in Eq.~\eqref{eq:TFI_alpha_1} incorporates the parameter encoding under a critical Hamiltonian characterized by a diverging equilibrium correlation length, however, the scaling exponent remains strictly bounded at the standard quantum limit, $\alpha = 1$.
Therefore, there is no criticality enhancement in the dynamic framework that utilizes the TFIM.
Indeed, the numerical calculation on the dynamic QFI in Ref.~\cite{skotiniotis2015quantum} shows no singularity at the phase transition point.

All these investigations prove that although the TFIM with nearest neighbour coupling exhibits quantum phase transition, it cannot provide metrological usefulness to achieve the quantum enhanced sensitivity when the probe state is separable or the eigenstate of the Hamiltonian (corresponds to the sudden quench scheme).
This indicates that non-local entanglement in the probe state is necessary is necessary to achieve the genuine quantum enhanced sensitivity when employing the TFIM for non-equilibrium sensing schemes.

\subsection{Example: XXZ spin chain in the external field}
The Hamiltonian of the ferromagnetic XXZ spin-1/2 spin chain in the external field is as follows~\cite{rams2018at}:
\begin{equation}
\label{eq:xxz_Hamiltonian}
H(\lambda)=-\sum_{i=1}^{N-1}(\sigma_i^x\sigma_{i+1}^x+\sigma_i^y\sigma_{i+1}^y+\eta\sigma_i^z\sigma_{i+1}^z)+\lambda \sum_{i=1}^N\sigma_i^x,
\end{equation}
where we assume open boundary conditions. 
$N$ is the number of spins and $\eta$ is an anisotropy parameter.
When $|\eta|\leq 1$, this model exhibits quantum phase transition at the critical point $\lambda=\lambda_c=0$.
Here, we assume $\eta=0$ and we denote $H_0=-\sum_{i=1}^{N-1}(\sigma_i^x\sigma_{i+1}^x+\sigma_i^y\sigma_{i+1}^y)$ and $H_1=\sum_{i=1}^N\sigma_i^x$.
For the sudden quench scheme at the critical point, the probe state $|\Psi_0(\lambda=0)\rangle$ is the ground state of $H_0$ and the parameter encoding is governed by the Hamiltonian $H_0+\delta\lambda H_1$.
Then, according to Eq.~\eqref{eq:enhancement_ratio_sudden_quench}, the enhancement ratio for the sudden quench scheme is 
\begin{equation}
\mathcal{R}_{\rm quench}=\frac{4\text{Var}_{|\Psi_0(\lambda=0)\rangle}[\sum_{i=1}^N\sigma_i^x]}{N}\propto N^{\frac{1}{2}},
\end{equation}
where $\text{Var}_{|\Psi_0(\lambda=0)\rangle}[\sum_{i=1}^N\sigma_i^x]\propto N^{3/2}$ is well-known in the literature~\cite{rams2018at}.
This indicates that the criticality-based sudden quench scheme using the XXZ spin chain can achieve the quantum-enhanced scaling.

Similar to the investigation on TFIM in Sec.~\ref{sec:dynamic_tfim}, since the XXZ spin chain only contains nearest-neighbour coupling, we can make similar discussions on the scaling behaviour of the enhancement ratio for general dynamic sensing schemes from the perspective of operator growth~\cite{shi2024universal}.
Specifically, using the Lieb-Robinson bound, we can prove that for the dynamic sensing scheme directly using the Hamiltonian $H(\lambda)$ in Eq.~\eqref{eq:xxz_Hamiltonian} to encode the parameter, the ultimate sensitivity will not surpass the standard quantum limit if the initial state is restricted to be separable states, even when approaching the critical point.

\section{Generalized sudden quench scheme\label{sec:general_sudden_quench}}
The sudden quench scheme that we have investigated in Sec.~\ref{sec:lmg_sudden_quench} for the LMG model exhibits only the standard quantum limit.
In this section, we propose the generalized sudden quench scheme that can explicitly take advantage of the criticality in the quantum many-body system.
Specifically, for the generalized sudden quench scheme, we consider the parameter encoding governed by $H_\mu=H_0+\mu H_1$, where $H_0=-\frac{1}{2J}J_z^2+\lambda J_x$ corresponds to the LMG Hamiltonian and $H_1=J_z$.
For the generalized sudden quench scheme, we choose the ground state $|\Psi_0(\lambda)\rangle$ of $H_0$ as the probe state and we can estimate $\mu$ from the evolved state $|\Psi(t)\rangle=e^{-iH_\mu t}|\Psi_0(\lambda)\rangle$.
For the sudden quench scheme, we consider $\mu\rightarrow 0$, and according to Eq.~\eqref{eq:enhancement_ratio_sudden_quench}, by calculating the QFI, we obtain the enhancement ratio that $\mathcal{R}_{\rm quench}=\frac{4\text{Var}_{|\Psi_0(\lambda)\rangle}[J_z]}{N}$.
In Fig.~\ref{fig:lmg_generalized_sudden_quench_bound}, we plot $\mathcal{R}_{\rm quench}$ as a function of $\lambda$ and it shows that the enhancement ratio decreases monotonously when $\lambda$ increases.
Therefore, the criticality of the system seems not playing a crucial role.

On the other hand, for the purpose of experimental implementation, we are particularly interested in the signal-to-noise ratio that corresponds to the collective spin measurement.
Here, we choose the collective spin measurement on $J_y$ and according to Eq.~\eqref{eq:sudden_quench_snr}, the corresponding signal-to-noise ratio can be calculated as follows:
\begin{equation}
{\rm SNR}|_{\mu \rightarrow 0} = \frac{\left\vert{} \int_0^t d\tau \, \langle \Psi_0 \vert{} [H_1, e^{i H_0 \tau} J_y e^{-i H_0 \tau}] \vert{} \Psi_0 \rangle \right\vert{}^2}{\langle \Psi_0 \vert{} J_y^2 \vert{} \Psi_0 \rangle - \langle \Psi_0 \vert{} J_y \vert{} \Psi_0 \rangle^2}.
\end{equation}
We can also define the enhancement ratio for the collective spin measurement as $\mathcal{C}_0(\lambda)=\max_t\left\{\frac{{\rm SNR}|_{\mu \rightarrow 0}}{Nt^2}\right\}$, and for this case, we can calculate that
\begin{equation}
\mathcal{C}_0(\lambda)=\frac{1}{N}\frac{\langle \Psi_0(\lambda) \vert{} J_x \vert{} \Psi_0(\lambda) \rangle^2}{\langle \Psi_0(\lambda) \vert{} J_y^2 \vert{} \Psi_0(\lambda) \rangle}.
\end{equation}
We plot $\mathcal{C}_0$ as a function of $\lambda$ in Fig.~\ref{fig:lmg_generalized_sudden_quench_peaks}, and it shows that the enhancement ratio for the collective spin measurement peaks near the pseudo-critical point for a finite-size system (when $N\rightarrow \infty$, it peaks exactly at the critical point).
Thus, criticality plays the crucial role to enhance the overall sensitivity.
Furthermore, we can also investigate the scaling behaviour of the enhancement ratio with respect to the system size.
For this purpose, we define the ultimate enhancement ratio that $\mathcal{C}_{\rm max}=\max_{\lambda,t}\left\{\frac{{\rm SNR}|_{\mu \rightarrow 0}}{Nt^2}\right\}$, namely the maximization is optimized over $\lambda$ and $t$.
In Fig.~\ref{fig:lmg_generalized_sudden_quench_scaling}, we plot $\mathcal{C}_{\rm max}$ as a function of $N$, and it shows that $\mathcal{C}_{\rm max}\propto N^{1/3}$, indicating that quantum-enhanced scaling is achieved.
Thus, the quantum criticality indeed provides the genuine metrological usefulness in the generalized sudden quench sensing scheme.

\begin{figure}
\includegraphics[width=0.5\textwidth]{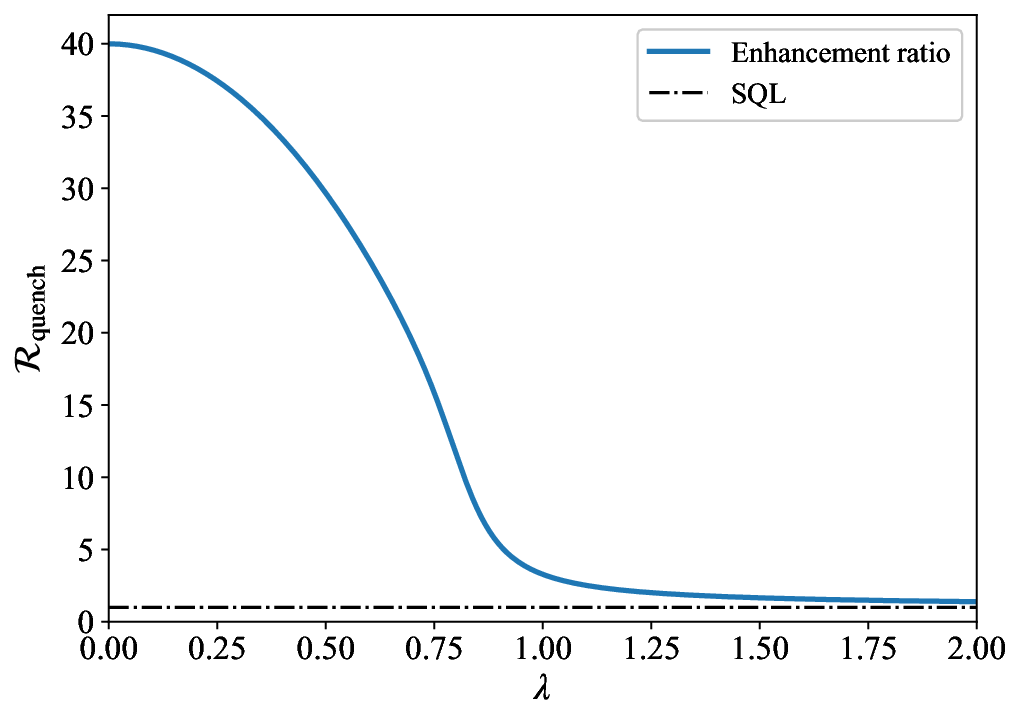}
\centering
\caption{\label{fig:lmg_generalized_sudden_quench_bound}Enhancement ratio for the generalized sudden quench scheme as a function of $\lambda$. For the calculation, we set $N=40$.}
\end{figure}

\begin{figure}
\includegraphics[width=0.5\textwidth]{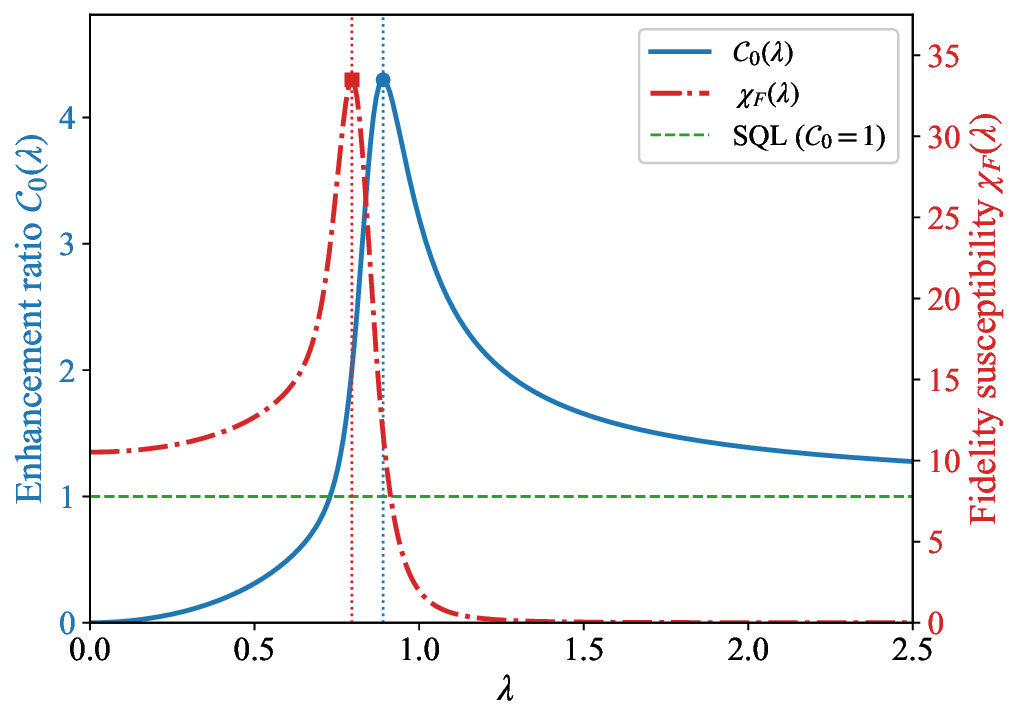}
\centering
\caption{\label{fig:lmg_generalized_sudden_quench_peaks}Enhancement ratio for the collective spin measurement and fidelity susceptibility as a function of $\lambda$. For the finite-size system ($N=40$ for this plot), the peak of the enhancement ratio is achieved slightly shifted from the pseudo-critical point. When $N\rightarrow \infty$, the values of $\lambda$ that correspond to the two peaks coincide.}
\end{figure}

\begin{figure}
\includegraphics[width=0.5\textwidth]{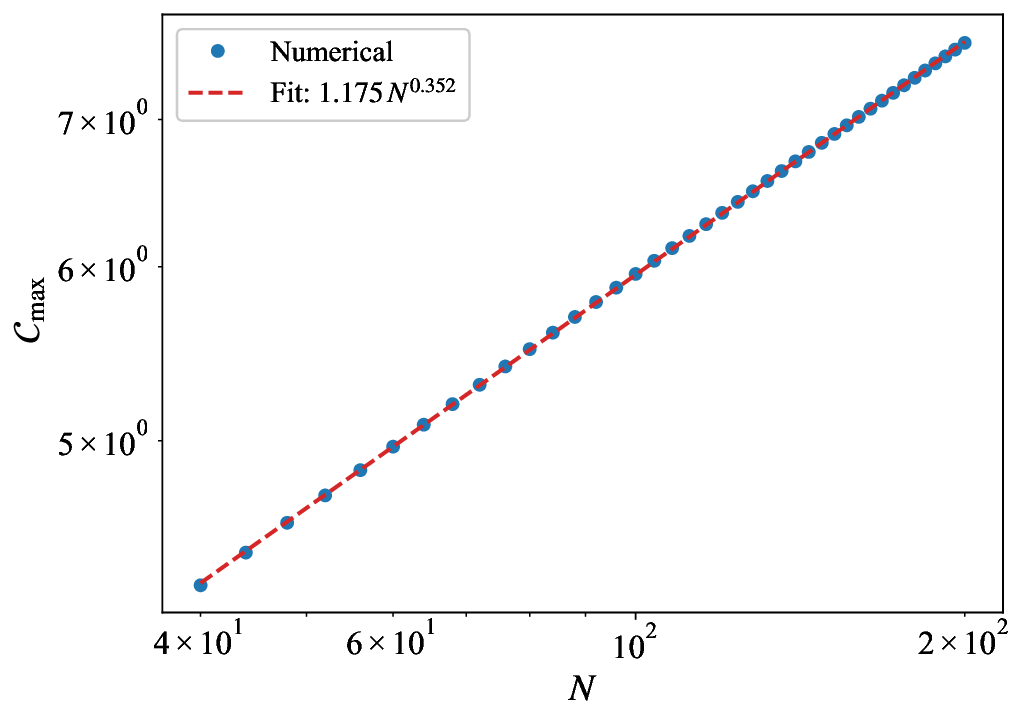}
\centering
\caption{\label{fig:lmg_generalized_sudden_quench_scaling}Scaling behaviour of enhancement ratio for the collective spin measurement with respect to the system size.}
\end{figure}

\section{Conclusion and discussion}

By comprehensively investigating the general dynamic sensing scheme, we established the universal theoretical framework for quantum many-body sensing schemes.
By deriving several inequalities and proving the no-go theorem, we reveal the role of interacting Hamiltonians played in non-linear metrology and dynamic sensing schemes.
Particularly, the scaling behaviour of the two-step Ramsey scheme can be the criterion to evaluate the metrological potential of the non-linear Hamiltonian employed in the general dynamic sensing scheme.
Utilizing our established theoretical framework, we revisit the criticality-based metrology, and clarify the role of criticality that played in the quantum enhancement.
By investigating various quantum many-body models that exhibit quantum phase transition, we calculate the enhancement ratio to capture the genuine quantum enhancement.
Particularly, we find that for some models, the criticality enhancement cannot emerge by employing the conventional sudden quench or dynamic sensing scheme.
We propose the generalized sudden quench scheme, where the criticality indeed result in genuine quantum enhancement, especially when making realistic measurements in practical experiments.
While this work focuses on single parameter estimation, our theoretical framework may be extended to the multiple parameter estimation in the future. 

\begin{acknowledgments}
This work was supported by Quantum Science and Technology-National Science and Technology Major Project (Grant No. 2024ZD0301000), the National Natural Science Foundation of China (Grant No. 12305031), Natural Science Foundation of Zhejiang Province,China (Grant No.LMS26A050001).
\end{acknowledgments}

\appendix
\section{Hermiticity of the Perturbative Expansion of the Transformed Local Generator\label{sec:hermiticity_tlg}}
The transformed local generator $h_\lambda$, defined as $h_\lambda = i U_\lambda^\dagger \partial_\lambda U_\lambda$, represents the physical observable governing the parameter encoding in quantum parameter estimation. Because $h_\lambda$ corresponds to a physical observable, it is fundamentally required to be a Hermitian operator, satisfying $h_\lambda^\dagger = h_\lambda$. 

When analytical solutions for the unitary dynamics are intractable, $h_\lambda$ can be evaluated using a perturbative expansion in powers of the encoding parameter $\lambda$. For a parameter-dependent Hamiltonian of the form $H_\lambda = H_0 + \lambda H_1$, we have established the series expansion, $h_\lambda = \sum_{n=0}^\infty \lambda^n h^{(n)}$.
In practical applications of dynamic quantum sensing, this infinite series must be truncated. For a truncated expansion $h_\lambda \approx \sum_{n=0}^k \lambda^n h^{(n)}$ to remain a physically valid observable (and to guarantee a real-valued QFI), it is necessary that each operator coefficient $h^{(n)}$ is strictly Hermitian on its own. Here, we provide a rigorous proof of this property using mathematical induction.

The $n$-th order term in the expansion is given by the multi-dimensional time integral
\begin{equation}
    h^{(n)} = \int_0^t ds \int_0^s ds_1 \dots \int_0^{s_{n-1}} ds_n \, C_n(s_n, \dots, s_1, s),
\end{equation}
where the integrand $C_n$ encapsulates the nested commutator structure:
\begin{equation}
    C_n = i^n \left[\tilde{H}_1(s_n), \left[\tilde{H}_1(s_{n-1}), \dots \left[\tilde{H}_1(s_1), \tilde{H}_1(s)\right]\dots\right]\right].
\end{equation}
Here, $\tilde{H}_1(\tau) = e^{iH_0\tau}H_1 e^{-iH_0\tau}$ is the perturbation in the interaction picture. Because the time variables $s_i$ are strictly real, proving $(h^{(n)})^\dagger = h^{(n)}$ reduces to proving that the integrand satisfies $C_n^\dagger = C_n$.

We begin by noting two fundamental properties. First, since the physical perturbation $H_1$ is Hermitian ($H_1^\dagger = H_1$), its representation in the interaction picture is also Hermitian, $\tilde{H}_1(\tau)^\dagger = \tilde{H}_1(\tau)$. Second, the Hermitian adjoint of a commutator obeys $[A, B]^\dagger = -[A^\dagger, B^\dagger]$.

Let us isolate the nested commutator component of the integrand by defining $N_n$:
\begin{equation}
    N_n = \left[\tilde{H}_1(s_n), \left[\tilde{H}_1(s_{n-1}), \dots \left[\tilde{H}_1(s_1), \tilde{H}_1(s)\right]\dots\right]\right].
\end{equation}
This allows us to write $C_n = i^n N_n$. The operator $N_n$ obeys the recursive relation $N_n = [\tilde{H}_1(s_n), N_{n-1}]$, with the base case $N_0 = \tilde{H}_1(s)$.

We proceed by mathematical induction to prove that $N_n^\dagger = (-1)^n N_n$ for all $n \ge 0$.
For the base case $n=0$, we have
\begin{equation}
    N_0^\dagger = \tilde{H}_1(s)^\dagger = \tilde{H}_1(s) = (-1)^0 N_0,
\end{equation}
which clearly holds. 

Assume that the relation holds for an arbitrary integer $n=k$, such that $N_k^\dagger = (-1)^k N_k$. Evaluating the adjoint for $n = k+1$ yields
\begin{align}
    N_{k+1}^\dagger &= [\tilde{H}_1(s_{k+1}), N_k]^\dagger = -[\tilde{H}_1(s_{k+1})^\dagger, N_k^\dagger].
\end{align}
Substituting the Hermiticity of $\tilde{H}_1$ and the inductive hypothesis $N_k^\dagger = (-1)^k N_k$, we obtain
\begin{align}
    N_{k+1}^\dagger &= -[\tilde{H}_1(s_{k+1}), (-1)^k N_k] \nonumber \\
    &= (-1)^{k+1} [\tilde{H}_1(s_{k+1}), N_k] \nonumber \\
    &= (-1)^{k+1} N_{k+1}.
\end{align}
Thus, by induction, the nested commutator of $n+1$ Hermitian operators (containing $n$ commutators) consistently acquires a phase factor of $(-1)^n$ under the Hermitian adjoint operation.

Finally, we apply this result to evaluate the full integrand $C_n$:
\begin{align}
    C_n^\dagger &= (i^n N_n)^\dagger = (-1)^{2n} i^n N_n\nonumber \\
\end{align}
Because $(-1)^{2n} = 1$ for all integers $n$, it follows directly that
\begin{equation}
    C_n^\dagger = i^n N_n = C_n.
\end{equation}
This confirms that the integrand $C_n$ is strictly Hermitian at every order $n$. Consequently, integrating $C_n$ over real time limits ensures that the resulting operator $h^{(n)}$ is strictly Hermitian. This proof guarantees that any finite-order perturbation $h_\lambda \approx \sum_{n=0}^k \lambda^n h^{(n)}$ remains a mathematically valid physical observable, providing a rigorous foundation for perturbative evaluations of dynamic parameter estimation sensitivity.

\section{Another Perturbative Expansion of Quantum Fisher Information\label{sec:perturbative_expansion}}

In general dynamic sensing, the target parameter $\lambda$ is encoded via the unitary evolution governed by the Hamiltonian $H_\lambda = \mu H_0 + \lambda H_1$. The ultimate precision for estimating $\lambda$ is bounded by the quantum Cram\'er-Rao bound, $\Delta \lambda \ge 1/\sqrt{F_\lambda}$, where $F_\lambda = 4\mathrm{Var}_{|\Psi_0\rangle}[h_\lambda]$ is the QFI evaluated with respect to the initial probe state $|\Psi_0\rangle$. The transformed local generator can be calculated as
\begin{equation}
    h_\lambda = \int_0^t e^{iH_\lambda s}H_1e^{-iH_\lambda s} ds.
    \label{eq:local_generator}
\end{equation}
To isolate and analyze the metrological advantage induced by the perturbation $\mu H_0$, we expand the transformed local generator in a power series of the perturbation strength $\mu$, yielding $h_\lambda = \sum_{n=0}^\infty \mu^n h_\lambda^{(n)}$. Transitioning to the interaction picture with respect to the unperturbed Hamiltonian $\lambda H_1$ and applying the Dyson series, we derive the exact expressions for the zeroth- and first-order generators:
\begin{align}
    h_\lambda^{(0)} &= H_1 t, \label{eq:h_zero} \\
    h_\lambda^{(1)} &= \frac{1}{\lambda} \int_0^t \left( H_0 - e^{i\lambda H_1 s} H_0 e^{-i\lambda H_1 s} \right) ds. \label{eq:h_first}
\end{align}
Substituting this expansion into the variance formula, the QFI correspondingly expands as $F_\lambda = \sum_{n=0}^\infty \mu^n F_\lambda^{(n)}$. The $n$-th order QFI coefficient can be systematically expressed as a sum over the symmetric covariances of the generator components, $F_\lambda^{(n)} = 4 \sum_{k=0}^n \mathrm{Cov}_{|\Psi_0\rangle}[h_\lambda^{(k)}, h_\lambda^{(n-k)}]$. Specifically, the zeroth-order term represents the unperturbed dynamics, $F_\lambda^{(0)} = 4t^2 \mathrm{Var}_{|\Psi_0\rangle}[H_1]$. The linear correction $F_\lambda^{(1)}$, which dictates the leading-order enhancement provided by $H_0$, simplifies to
\begin{equation}
    F_\lambda^{(1)} = 8t \mathrm{Cov}_{|\Psi_0\rangle}[H_1, h_\lambda^{(1)}].
    \label{eq:F1_covariance}
\end{equation}


To demonstrate the physical utility of this perturbative framework, we consider a collective spin system of $N=2j$ identical particles. We assign the perturbation as the non-linear one-axis twisting Hamiltonian $H_0 = -J_z^2$ and the parameter-encoding Hamiltonian as $H_1 = J_x$. We prepare the initial probe in a general separable spin coherent state,
\begin{equation}
    |\Psi_0\rangle = e^{i\phi J_z}e^{i\theta J_y}|j,j\rangle,
    \label{eq:coherent_state}
\end{equation}
where $|j,j\rangle$ denotes the highest-weight eigenstate of the $J_z$ operator.

By rotating the observables into the eigenbasis of the highest-weight state and contracting them using the fundamental $SU(2)$ covariance tensors, we bypass the direct nested commutators and obtain the exact analytic form of the first-order QFI correction:
\begin{align}
    F_\lambda^{(1)} =& \frac{t j(2j-1)}{\lambda^2} \sin\theta \cos\phi \Big[ - 8 \sin^2(\lambda t) \sin\theta \cos\theta \sin\phi \nonumber \\
    & +\big(2\lambda t - \sin(2\lambda t)\big) (\sin^2\theta\sin^2\phi - \cos^2\theta)\Big].
    \label{eq:F1_exact}
\end{align}

For metrological applications, we can define the estimation rate, $R = F_\lambda^{(1)}/t^2$, as the figure of merit. To identify the fundamental limits of this sensing scheme, we maximize $R$ over the initial spatial orientation of the coherent state $(\theta, \phi)$ and the encoding time $t$. Transforming the angles into Cartesian coordinates on the Bloch sphere and optimizing the azimuthal and polar projections yields a geometrically optimized time-dependent rate:
\begin{equation}
\begin{aligned}
    &R_{\max}(t) \\
    &= \frac{4 j(2j-1)}{3\sqrt{3} \lambda} \sqrt{ \left(1 - \frac{\sin(2\lambda t)}{2\lambda t}\right)^2 + 4\left(\frac{1 - \cos(2\lambda t)}{2\lambda t}\right)^2 }.
    \label{eq:R_max_t}
    \end{aligned}
\end{equation}
Notably, this optimization strictly constrains the optimal mean spin projection to $\langle J_x \rangle/j = 1/\sqrt{3}$. Maximizing the remaining dimensionless temporal factor numerically, we locate the peak operational time at $\lambda t \approx 1.383$. At this optimal interaction time, the global maximum rate evaluates to
\begin{equation}
    R_{\max} \approx 1.264 \frac{j(2j-1)}{\lambda}.
    \label{eq:R_max_global}
\end{equation}

This result explicitly reveals the emergence of Heisenberg-limited scaling. For any unperturbed separable spin coherent state, the QFI is constrained by $F_\lambda^{(0)} \propto \mathcal{O}(j)$, strictly limiting the precision to the standard quantum limit, $\Delta \lambda \propto 1/\sqrt{N}$. In contrast, Eq.~(\ref{eq:R_max_global}) demonstrates that the first-order correction scales quadratically with the total spin, $\mathcal{O}(j^2)$. Because $j^2 \approx N^2/4$ in the macroscopic limit, the nonlinear one-axis twisting perturbation rapidly generates dynamically entangled squeezed states, elevating the metrological precision to the optimal Heisenberg limit, $\Delta \lambda \propto 1/N$.

\section{Exact Fluctuation Dynamics in the Lipkin-Meshkov-Glick Model}

For our dynamical analysis, we decompose the LMG Hamiltonian into an unperturbed nonlinear generator $H_0 = -\frac{1}{2J}J_z^2$ and a driving field $H_1 = J_x$. The system is initialized in a general spin coherent state, serving as the metrological probe:
\begin{equation}
    |\Psi_0\rangle = e^{i\phi J_z}e^{i\theta J_y}|j,j\rangle,
\end{equation}
where $|j,j\rangle$ is the maximally polarized state along the $z$-axis. Our primary objective is to analytically evaluate and subsequently maximize the variance of the time-evolved operator $\tilde{H}_1(t_1) = e^{iH_0 t_1}H_1 e^{-iH_0 t_1}$ evaluated over the initial probe state $|\Psi_0\rangle$. 

To evaluate the Heisenberg-picture operator, we define the effective one-axis twisting phase $\chi = t_1 / (2J)$. Expressing $J_x = \frac{1}{2}(J_+ + J_-)$ and utilizing the exact commutator relations $f(J_z)J_\pm = J_\pm f(J_z \pm 1)$, the time-evolved operator takes the form:
\begin{equation}
    \tilde{H}_1(t_1) = \frac{1}{2} \left[ J_+ e^{-i\chi(2J_z + 1)} + e^{i\chi(2J_z + 1)} J_- \right].
    \label{eq:H1_tilde}
\end{equation}
Because the initial probe state $|\Psi_0\rangle$ is a separable product state of $2J$ independent spins on the Bloch sphere, characterized by the orientation angles $(\theta, \phi)$, the expectation values can be computed exactly. Tracing over the individual spins yields a complex decay factor $z_1 = \cos\chi - i\sin\chi\cos\theta$. The first moment is thus exactly derived as
\begin{equation}
    \langle\Psi_0| \tilde{H}_1(t_1) |\Psi_0\rangle = J \sin\theta \, \mathrm{Re}\left[ e^{-i\phi} z_1^{2J-1} \right].
\end{equation}
To compute the variance, we require the second moment $\langle \tilde{H}_1^2(t_1) \rangle$. Squaring Eq.~(\ref{eq:H1_tilde}) and employing the identity $J_+ J_- + J_- J_+ = 2(J^2 - J_z^2)$, which trivially commutes with $e^{-i\chi J_z^2}$, we identify a secondary decay factor $z_2 = \cos(2\chi) - i\sin(2\chi)\cos\theta$. Evaluating the expectation value provides the exact second moment:
\begin{equation}
\begin{aligned}
    &\langle\Psi_0| \tilde{H}_1^2(t_1) |\Psi_0\rangle\\
    & = \frac{J}{2} + \frac{J(2J-1)}{4} \sin^2\theta \left( 1 + \mathrm{Re}\left[ e^{-2i\phi} z_2^{2J-2} \right] \right).
    \end{aligned}
\end{equation}
The exact variance $\mathrm{Var}_{|\Psi_0\rangle}[\tilde{H}_1(t_1)] = \langle \tilde{H}_1^2(t_1) \rangle - \langle \tilde{H}_1(t_1) \rangle^2$ is fundamentally difficult to analyze algebraically in its current form. For numerical stability in optimal parameter searches and physical transparency, we cast the complex bases into polar form $z_m = r_m e^{i\delta_m}$, where
\begin{align}
    r_m &= \sqrt{\cos^2(m\chi) + \sin^2(m\chi)\cos^2\theta}, \\
    \delta_m &= \mathrm{atan2}\left(-\sin(m\chi)\cos\theta, \cos(m\chi)\right).
\end{align}
This yields a rigorously real, closed-form expression for the fluctuation dynamics:
\begin{equation}
\begin{aligned}
    &\mathrm{Var}_{|\Psi_0\rangle}[\tilde{H}_1(t_1)] =\\
    & \frac{J}{2} + \frac{J(2J-1)}{4}\sin^2\theta\left[ 1 + r_2^{2J-2}\cos(2\phi - (2J-2)\delta_2) \right] \\
    &\quad - J^2\sin^2\theta \, r_1^{4J-2}\cos^2(\phi - (2J-1)\delta_1).
        \end{aligned}
    \label{eq:exact_variance}
\end{equation}

For metrological tasks, maximizing the variance of the probe operator is crucial for achieving high phase sensitivities, bounded fundamentally by $\langle J_\alpha^2 \rangle \le J^2$. We seek to maximize Eq.~(\ref{eq:exact_variance}) over the parameter space $(\theta, \phi, t_1)$. 
To achieve the absolute upper bound, the negative subtractive term (corresponding to the squared first moment) must vanish, while the positive additive terms are simultaneously maximized. Setting the subtractive term to zero requires $r_1 = 0$, which implies both $\cos(\chi) = 0$ and $\cos\theta = 0$. This rigorously restricts the optimal initial state to the Bloch sphere equator ($\theta = \pi/2$) and sets the evolution time to $t_1 = (2m + 1)\pi J$ for any integer $m$, yielding an effective twisting phase $\chi = \pi/2$.
Substituting $\theta = \pi/2$ and $\chi = \pi/2$ simplifies the secondary polar parameters to $r_2 = 1$ and $\delta_2 = \pi$. The variance expression reduces to
\begin{equation}
    V = \frac{J}{2} + \frac{J(2J-1)}{4} \left[ 1 + \cos(2\phi - 2(J-1)\pi) \right].
\end{equation}
Noting that $2J = N$ (the total particle number), the argument of the cosine can be physically recast as $2\phi - N\pi$. The variance is maximized when this cosine term equals unity, leading to parity-dependent optimal azimuthal angles: For even $N$, $\phi = 0$ or $\pi$ (state aligned along $\pm x$); For odd $N$, $\phi = \pi/2$ or $3\pi/2$ (state aligned along $\pm y$).

Under these optimized parameter regimes, the term in the square brackets peaks at $2$, and the global maximum of the variance evaluates precisely to
\begin{equation}
    V_{\mathrm{max}} = \frac{J}{2} + \frac{J(2J-1)}{4}(2) = J^2.
\end{equation}
This algebraic result confirms that the dynamics reach the absolute theoretical ceiling ($J^2 = N^2 / 4$). Physically, evolving an equatorial coherent state with the optimal one-axis twisting interaction naturally generates a macroscopic quantum superposition, or GHZ-like state. In this non-Gaussian regime, the expectation value $\langle J_x \rangle = 0$, but the quantum fluctuations $\langle J_x^2 \rangle$ saturate the fundamental limit, which is an essential prerequisite for approaching Heisenberg-limited precision in quantum parameter estimation.

\section{Asymptotic Scaling of the Enhancement Ratio}
\label{sec:asymptotic_scaling}

To evaluate the ultimate limits of the metrological scheme in the macroscopic regime, we investigate the asymptotic behaviour of the enhancement ratio $\mathcal{R}_1$ for large values of $j$ ($j \gg 1$). The integrals correspond to $\langle h_\lambda\rangle$ and $\langle h_\lambda^2\rangle$ in Sec.~\ref{sec:LMG_dynamic_sensing_re} encapsulate the relevant quantum dynamics, and while their exact analytical evaluations are cumbersome for arbitrary $j$, their long-$j$ behaviour can be extracted precisely. For large $j$, the integrands involve high powers of cosine functions and are thus heavily dominated by their behaviour near the origin. This allows us to employ a Gaussian approximation by rescaling the integration variables.

Let us first consider the integral $I_1=\langle h_\lambda\rangle$, given by
\begin{equation}
    I_1 = j \int_0^t \left( \cos \frac{s}{2j} \right)^{2j-1} \mathrm{d}s. \label{eq:I1_def}
\end{equation}
To extract the leading-order asymptotic behavior, we introduce the rescaled dimensionless integration variable $s = 2\sqrt{j} u$, alongside the correspondingly rescaled time $t = 2\sqrt{j} U$. Taking the limit as $j \to \infty$, the integrand reduces to a Gaussian form:
\begin{equation}
    \lim_{j \to \infty} \left( \cos \frac{u}{\sqrt{j}} \right)^{2j-1} = \lim_{j \to \infty} \left( 1 - \frac{u^2}{2j} \right)^{2j} = e^{-u^2}.
\end{equation}
Consequently, the integral $I_1$ can be accurately approximated as
\begin{equation}
    I_1 \simeq 2j^{3/2} \int_0^U e^{-u^2} \mathrm{d}u,
\end{equation}
which dictates that its square scales asymptotically as
\begin{equation}
    I_1^2 \simeq 4j^3 \int_0^U \int_0^U e^{-(u_1^2 + u_2^2)} \mathrm{d}u_1 \mathrm{d}u_2. \label{eq:I1_sq_asymp}
\end{equation}

Next, we apply the same scaling transformation to $I_2=\langle h_\lambda^2\rangle$, setting $s_1 = 2\sqrt{j} u_1$ and $s_2 = 2\sqrt{j} u_2$. For large $j$, the high-power trigonometric components in the integrand of $I_2$ asymptotically approach
\begin{align}
    \cos^{2j-2}\left(\frac{u_1+u_2}{\sqrt{j}}\right) &\simeq e^{-(u_1+u_2)^2}, \nonumber \\
    \cos^{2j-1}\left(\frac{u_1-u_2}{\sqrt{j}}\right) &\simeq e^{-(u_1-u_2)^2}.
\end{align}
Furthermore, the leading-order terms of the polynomial coefficients simplify as $j(2j-1)/4 \simeq j^2/2$ and $j(2j+1)/4 \simeq j^2/2$. Substituting these approximations back into $I_2$, the terms within the square brackets coalesce into
\begin{equation}
    \frac{j^2}{2} \left[ e^{-(u_1+u_2)^2} + e^{-(u_1-u_2)^2} \right] = j^2 e^{-(u_1^2 + u_2^2)} \cosh(2u_1 u_2).
\end{equation}
Accounting for the integration measure $\mathrm{d}s_1 \mathrm{d}s_2 = 4j \mathrm{d}u_1 \mathrm{d}u_2$, we obtain the asymptotic form for the double integral:
\begin{equation}
    I_2 \simeq 4j^3 \int_0^U \int_0^U e^{-(u_1^2 + u_2^2)} \cosh(2u_1 u_2) \mathrm{d}u_1 \mathrm{d}u_2. \label{eq:I2_asymp}
\end{equation}

We can now evaluate the numerator of the enhancement ratio, $I_2 - I_1^2$. Strikingly, the $\mathcal{O}(j^3)$ terms do not cancel out. Subtracting Eq.~(\ref{eq:I1_sq_asymp}) from Eq.~(\ref{eq:I2_asymp}) yields
\begin{equation}
    I_2 - I_1^2 \simeq 4j^3 \int_0^U \int_0^U e^{-(u_1^2 + u_2^2)} \left[ \cosh(2u_1 u_2) - 1 \right] \mathrm{d}u_1 \mathrm{d}u_2. \label{eq:numerator}
\end{equation}
Let us define the dimension-reduced integral over the scaled parameter $U$ as
\begin{equation}
    M(U) = \int_0^U \int_0^U e^{-(u_1^2 + u_2^2)} \left[ \cosh(2u_1 u_2) - 1 \right] \mathrm{d}u_1 \mathrm{d}u_2.
\end{equation}
Because $\cosh(x) > 1$ for all nonzero $x$, the integrand is strictly positive, guaranteeing that $M(U) > 0$ for any finite $U > 0$.

To determine the enhancement ratio $\mathcal{R}_1$ in Eq.~\eqref{eq:enhancement_ratio_LMG}, we substitute the rescaled time bound $t = 2\sqrt{j} U$ into the denominator $jt^2$, which yields $jt^2 = 4j^2 U^2$. The expression for the ratio at a given rescaled time then becomes
\begin{equation}
    \frac{I_2 - I_1^2}{jt^2} \simeq \frac{4j^3 M(U)}{4j^2 U^2} = j \left( \frac{M(U)}{U^2} \right). \label{eq:ratio_U}
\end{equation}
Maximizing this ratio over the physical interaction time $t$ is mathematically equivalent to maximizing the scale-invariant function $g(U) \equiv M(U)/U^2$ over the dimensionless parameter $U$. 

We can determine the limiting behavior of $g(U)$ analytically. A Taylor expansion of $M(U)$ for small durations ($U \ll 1$) reveals that $M(U) \simeq \frac{2}{9}U^6$, implying that $g(U) \simeq \frac{2}{9}U^4$. Conversely, in the long-time limit ($U \to \infty$), the integral boundaries can be extended to infinity, leading to $M(U) \propto U$ and consequently $g(U) \propto 1/U \to 0$. Since $g(U)$ is continuous, strictly positive for $U > 0$, and vanishes at both limits $U \to 0$ and $U \to \infty$, it must attain a global maximum at some optimal, finite rescaled time $U_{\mathrm{opt}}$.

Let $C = \max_{U} g(U)$ be this maximum value. Numerical optimization of this purely mathematical function yields a strictly positive, $j$-independent constant $C \approx 0.15$. 
Crucially, the independence of the constant $C$ from the parameter $j$ can be rigorously established analytically without resorting to numerical evaluation. The rescaled function $g(U) \equiv M(U)/U^2$ depends solely on the dimensionless integration bound $U$ and dummy variables, containing no explicit or implicit dependence on $j$. The physical parameter $j$ acts merely as a scaling factor in the bijective mapping $U = t/(2\sqrt{j})$ between the physical interaction time $t$ and the dimensionless parameter $U$. Because $j$ is a finite positive integer, sweeping $t$ across the physical domain $(0, \infty)$ corresponds to sweeping $U$ across the identical unconstrained domain $(0, \infty)$. Therefore, the optimization $\max_{t} g(t/(2\sqrt{j}))$ is mathematically equivalent to a scale-invariant optimization $\max_{U} g(U)$. Since $g(U)$ is continuous, strictly positive for all $U > 0$, and vanishes at both asymptotic limits $U \to 0$ and $U \to \infty$, the extreme value theorem dictates that it must attain a global maximum at some finite critical point $U_{\mathrm{opt}}$. The resulting maximal value $C \equiv g(U_{\mathrm{opt}})$ is thus an absolute, dimensionless mathematical constant dictated entirely by the underlying geometry of the integral $M(U)$.
The enhancement ratio is thus given by
\begin{equation}
    \mathcal{R}_1 = \max_t \left\{ \frac{I_2 - I_1^2}{j t^2} \right\} \simeq C j.
\end{equation}
This derivation rigorously demonstrates that the maximized enhancement ratio scales linearly with $j$. Returning to the initial scaling ansatz $\mathcal{R}_1 \propto j^\alpha$, we conclude that the scaling exponent is exactly $\alpha = 1$, indicating a fundamental Heisenberg-scaling advantage within this metrological protocol.

\section{Dynamic QFI of the LMG Model\label{sec:dynamic_qfi_lmg}}
For an arbitrary pure probe state expanded in the Dicke basis, $\ket{\Psi_0} = \sum_{m=-j}^j c_m \ket{j,m}$, the QFI is given by the variance of the generator, $F_\lambda = 4\text{Var}_{\ket{\Psi_0}}[h_\lambda]$. To compute this, we first determine the non-zero transition matrix elements of $h_\lambda$. Since $h_\lambda$ in Eq.~\eqref{eq:tlg_LMG_zero} is composed of ladder operators multiplied by functions of $J_z$, it couples only adjacent magnetic sublevels:
\begin{equation}
    h_\lambda \ket{j,m} = \mathcal{M}_m \ket{j, m+1} + \mathcal{M}_{m-1}^* \ket{j, m-1},
\end{equation}
where the transition amplitude $\mathcal{M}_m \equiv \bra{j,m+1}h_\lambda\ket{j,m}$ is exactly given by
\begin{equation}
    \mathcal{M}_m = ij \frac{e^{-i \frac{t}{2j} (1+2m)} - 1}{1+2m} \sqrt{j(j+1)-m(m+1)}.
\end{equation}
The squared magnitude of this element, dictating the diagonal contributions of the second moment, is
\begin{equation}
    |\mathcal{M}_m|^2 = 4j^2 \frac{\sin^2\left[ \frac{t}{4j} (1+2m) \right]}{(1+2m)^2} \left[ j(j+1)-m(m+1) \right].
\end{equation}

By projecting the first and second moments of $h_\lambda$ onto the initial probe state $\ket{\Psi_0}$, we obtain the full QFI. The expectation value $\langle h_\lambda \rangle$ contains nearest-neighbor cross terms, while $\langle h_\lambda^2 \rangle$ includes both diagonal and next-nearest-neighbor transitions. Combining these yields the closed-form expression for the dynamic QFI:
\begin{align}
    F_\lambda &= 4 \left\{ \sum_{m=-j}^j |c_m|^2 \left( |\mathcal{M}_m|^2 + |\mathcal{M}_{m-1}|^2 \right) \right. \nonumber \\
    &\quad + 2 \text{Re} \sum_{m=-j}^{j-2} c_{m+2}^* c_m \mathcal{M}_{m+1} \mathcal{M}_m \nonumber \\
    &\quad \left. - \left( 2 \text{Re} \sum_{m=-j}^{j-1} c_{m+1}^* c_m \mathcal{M}_m \right)^2 \right\},
\end{align}
with the boundary condition that $\mathcal{M}_m = 0$ for $m \ge j$ and $m < -j$. 

Specifically, we consider the spin coherent state as the probe state, 
\begin{equation}
    \ket{\Psi_0} = e^{i\theta J_y}\ket{j,j} = \sum_{m=-j}^j c_m \ket{j,m},
\end{equation}
where the coefficients $c_m$ are given by the Wigner $d$-matrix:
\begin{equation}
    c_m = \left(\cos\frac{\theta}{2}\right)^{j+m}\left(\sin\frac{\theta}{2}\right)^{j-m}\sqrt{\binom{2j}{j+m}}.
\end{equation}
Because these coefficients are purely real, we can extract the complex phase from the transition amplitudes $\mathcal{M}_m$ to eliminate all complex conjugates and cross-terms in $F_\lambda$. Factoring $\mathcal{M}_m$ into a purely real envelope function $f_m$ and a phase factor yields
\begin{equation}
    f_m = 2j \frac{\sin\left[\frac{t}{4j}(1+2m)\right]}{1+2m} \sqrt{j(j+1)-m(m+1)},
\end{equation}
\begin{equation}
    \mathcal{M}_m = f_m \exp\left[-i \frac{t}{4j}(1+2m)\right].
\end{equation}
This factorization simplifies the constituent matrix elements into purely real trigonometric functions. By shifting the summation index on the diagonal terms, the sums merge over a bounded range. Substituting these real-valued reductions back into the variance provides a highly symmetric, explicitly real closed-form expression:
\begin{align}
    F_\lambda &= 4 \left\{ \sum_{m=-j}^{j-1} (c_m^2 + c_{m+1}^2) f_m^2 \right. \nonumber \\
    &\quad + 2 \sum_{m=-j}^{j-2} c_{m+2} c_m f_{m+1} f_m \cos\left[ \frac{t}{j}(m+1) \right] \nonumber \\
    &\quad \left. - 4 \left( \sum_{m=-j}^{j-1} c_{m+1} c_m f_m \cos\left[ \frac{t}{4j}(1+2m) \right] \right)^2 \right\}.
\end{align}
This exact formulation enables the direct numerical evaluation of the Cram\'er-Rao bounds across varying parameters.

%
%

\section{Closed-form Analytic Expression for the Fidelity Susceptibility of the TFIM\label{sec:tfim_fidelity_susceptibility}}
The summation in Eq.~(\ref{eq:ising_fidelity_susceptibility}) can be evaluated exactly by mapping it to a complex contour integral. Let $z_m = e^{i k_m}$. Since $k_m = \frac{(2m-1)\pi}{N}$, the variables $z_m$ are exactly the $N$ roots of the polynomial $z^N + 1 = 0$.
Using $\cos k = (z+z^{-1})/2$ and $\sin k = (z-z^{-1})/(2i)$, the summand can be written as a complex function $f(z)$:
\begin{equation}
f(z) = \frac{-(z^2-1)^2}{4(z-\lambda)^2 (\lambda z - 1)^2}.
\end{equation}
Because $f(z)$ is symmetric under $z \to 1/z$, summing over the $N/2$ pairs of conjugate roots is equivalent to summing over all $N$ roots:
\begin{equation}
\chi_F(\lambda) = \frac{1}{8} \sum_{z^N+1=0} f(z).
\end{equation}
This discrete sum over the roots can be extracted by integrating $f(z)$ weighted by the logarithmic derivative of $z^N+1$:
\begin{equation}
\frac{1}{8} \sum_{z^N+1=0} f(z) = \frac{1}{8} \frac{1}{2\pi i} \oint_{\Gamma} f(z) \frac{N z^{N-1}}{z^N + 1} dz.
\end{equation}
Where $\Gamma$ encloses only the roots of $z^N+1$. By deforming the contour to infinity, the sum equals the negative sum of the residues of $f(z) \frac{N z^{N-1}}{z^N+1}$ at the poles of $f(z)$ (which are second-order poles at $z = \lambda$ and $z = \lambda^{-1}$) and the residue at infinity.
Evaluating these residues algebraically:
\begin{equation}
\begin{aligned}
\text{Res}_{z=\lambda} + \text{Res}_{z=\lambda^{-1}} =& \frac{N(1-\lambda^N)}{2(\lambda^2-1)(\lambda^N+1)} \\
&- \frac{N(2N\lambda^N - \lambda^{2N} + 1)}{4\lambda^2(\lambda^N+1)^2},
\end{aligned}
\end{equation}
and $\text{Res}_{z=\infty} = -\frac{N}{4\lambda^2}$.
Substituting these into the contour equality precisely yields the closed-form analytic expression as
\begin{equation}
\chi_F(\lambda)=\frac{N}{16(\lambda^N+1)^2} \left[ \frac{\lambda^{2N}-1}{\lambda^2-1} + \lambda^{N-2}(N - 1 - \lambda^N) \right],
\end{equation}
for $\lambda \neq 1$ and $\chi_F(\lambda) =\frac{N(N-1)}{32}$ for $\lambda = 1$, where we have assumed $N$ is even.

\section{Transformed Local Generator for the TFIM\label{sec:tfim_exact_tlg}}
We denote the Hamiltonian of the TFIM as follows:
\begin{equation}
    H_{\rm IS}(\lambda) = -\sum_{i=1}^N \sigma_i^z \sigma_{i+1}^z - \lambda \sum_{i=1}^N \sigma_i^x \equiv H_0 + \lambda H_1,
\end{equation}
with the periodic boundary conditions ($\sigma_{N+1}^z = \sigma_1^z$).
Thus, the transformed local generator is
\begin{equation}
    h_\lambda = \int_0^t H_1(s) \mathrm{d}s, \label{eq:h_lambda_def}
\end{equation}
where $H_1(s) = e^{iH_{\rm IS}(\lambda)s} H_1 e^{-iH_{\rm IS}(\lambda)s}$.

To obtain an exact analytic expression for $h_\lambda$, we map the spin chain to a system of non-interacting spinless fermions via the Jordan-Wigner transformation. Following a Fourier transform to momentum space and exploiting the translational invariance of the even-parity ground-state sector, the Hamiltonian block-diagonalizes into independent $2 \times 2$ Nambu subspaces. These subspaces are spanned by the spinors $\Psi_k = (c_k, c_{-k}^\dagger)^T$ for each pseudo-momentum $k = (2m-1)\pi/N$, with $m = 1, 2, \dots, N/2$. 

In this Nambu pseudo-spin representation, the system is described by independent effective magnetic fields acting on each momentum mode:
\begin{equation}
    H_{\rm IS}(\lambda) = \sum_{k>0} \vec{B}_k \cdot \vec{\sigma}^{(k)},
\end{equation}
where $\vec{\sigma}^{(k)} = (\sigma_x^{(k)}, \sigma_y^{(k)}, \sigma_z^{(k)})$ are the Pauli matrices acting within the $k$-th subspace, and the effective pseudo-magnetic field is $\vec{B}_k = (0, -2\sin k, 2(\lambda - \cos k))$. The quasiparticle excitation energy is given by the magnitude of this field, $\epsilon_k = |\vec{B}_k| = 2\sqrt{1 + \lambda^2 - 2\lambda\cos k}$. Applying a Bogoliubov transformation, we parameterize the field direction using the angles $\sin\theta_k = 2\sin k / \epsilon_k$ and $\cos\theta_k = 2(\lambda - \cos k) / \epsilon_k$.

In the fermionic representation, the transverse magnetization operator $H_1$ simplifies to a purely longitudinal operator in the Nambu basis, $H_1 = 2 \sum_{k>0} \sigma_z^{(k)}$. Consequently, the time evolution of this operator decomposes into independent $\mathfrak{su}(2)$ rotations of each $\sigma_z^{(k)}$ around its corresponding local field $\vec{B}_k$. Applying the Rodrigues rotation formula, the Heisenberg-evolved generator is obtained exactly as
\begin{equation}
    H_1(s) = 2 \sum_{k>0} \left[ v_x^{(k)}(s) \sigma_x^{(k)} + v_y^{(k)}(s) \sigma_y^{(k)} + v_z^{(k)}(s) \sigma_z^{(k)} \right],
\end{equation}
where the time-dependent coefficients capture the spin precession frequencies dictated by the spectral gap:
\begin{align}
    v_x^{(k)}(s) &= -\sin\theta_k \sin(2\epsilon_k s), \nonumber \\
    v_y^{(k)}(s) &= -\sin\theta_k \cos\theta_k \left[ 1 - \cos(2\epsilon_k s) \right], \nonumber \\
    v_z^{(k)}(s) &= \cos^2\theta_k + \sin^2\theta_k \cos(2\epsilon_k s).
\end{align}

Integrating these precessing components over the interval $[0, t]$ according to Eq.~(\ref{eq:h_lambda_def}) yields the exact closed-form expression for the transformed local generator:
\begin{equation}
    h_\lambda = 2 \sum_{k>0} \left[ G_x^{(k)}(t) \sigma_x^{(k)} + G_y^{(k)}(t) \sigma_y^{(k)} + G_z^{(k)}(t) \sigma_z^{(k)} \right].
\end{equation}
The time-integrated vector components $\vec{G}^{(k)}(t) = \int_0^t \vec{v}^{(k)}(s) \mathrm{d}s$ evaluate analytically to
\begin{align}
    G_x^{(k)}(t) &= -\frac{\sin\theta_k}{\epsilon_k} \sin^2(\epsilon_k t), \label{eq:Gx} \\
    G_y^{(k)}(t) &= -\sin\theta_k \cos\theta_k \left( t - \frac{\sin(2\epsilon_k t)}{2\epsilon_k} \right), \label{eq:Gy} \\
    G_z^{(k)}(t) &= t \cos^2\theta_k + \frac{\sin^2\theta_k}{2\epsilon_k} \sin(2\epsilon_k t). \label{eq:Gz}
\end{align}

\section{Proof of the Scaling of the Two-step Ramsey Sensing Scheme for the TFIM\label{sec:proof_scaling_tfim}}
We now prove that for any separable initial state $|\Psi_{\mathrm{sep}}\rangle$ in the local spin basis, the maximum variance of the evolved generator $O(t_0) = e^{iH_0 t_0}H_1 e^{-iH_0 t_0}$ is strictly bounded by the standard quantum limit:
\begin{equation}
\label{eq:alpha_scaling_claim}
\max_{|\Psi_{\mathrm{sep}}\rangle,\, t_0} \left\{ \mathrm{Var}_{|\Psi_{\mathrm{sep}}\rangle}\!\left[e^{iH_0 t_0} H_1 e^{-iH_0 t_0}\right] \right\} \propto N^\alpha, 
\end{equation}
with $\alpha = 1$.
With the general pure product states $|\Psi_{\mathrm{sep}}\rangle = \bigotimes_{k=1}^N |\psi_k\rangle$. Expanding the variance of $O(t_0) = \sum_{i=1}^N o_i(t_0)$ gives
\begin{equation}
\mathrm{Var}_{|\Psi_{\mathrm{sep}}\rangle}[O(t_0)] = \sum_{i=1}^N \sum_{j=1}^N \mathrm{Cov}_{|\Psi_{\mathrm{sep}}\rangle}\big(o_i(t_0), o_j(t_0)\big),
\label{eq:var_cov_expansion}
\end{equation}
where $\mathrm{Cov}_{|\Psi_{\mathrm{sep}}\rangle}(o_i, o_j) = \langle o_i o_j \rangle - \langle o_i \rangle\langle o_j \rangle$ is symmetric because $[o_i(t_0), o_j(t_0)] = e^{iH_0 t_0}[\sigma_i^x, \sigma_j^x]e^{-iH_0 t_0} = 0$.

From Eq.~\eqref{eq:heisenberg_H1_cluster}, each local operator $o_i(t_0)$ has spatial support strictly confined to the three contiguous sites $S_i = \{i-1, i, i+1\}$ for all $t_0 \in \mathbb{R}$. In any product state $|\Psi_{\mathrm{sep}}\rangle$, expectation values of operators with disjoint spatial supports factorize identically:
\begin{equation}
S_i \cap S_j = \emptyset \implies \langle o_i(t_0) o_j(t_0) \rangle = \langle o_i(t_0) \rangle \langle o_j(t_0) \rangle.
\end{equation}
Consequently, $\mathrm{Cov}_{|\Psi_{\mathrm{sep}}\rangle}(o_i(t_0), o_j(t_0)) = 0$ whenever the lattice distance satisfies $\mathrm{dist}(i,j) = \min(|i-j|, N-|i-j|) \ge 3$. For $N \ge 5$, Eq.~\eqref{eq:var_cov_expansion} truncates to exactly $5N$ terms:
\begin{equation}
\begin{aligned}
&\mathrm{Var}_{|\Psi_{\mathrm{sep}}\rangle}[O(t_0)]\\
& = \sum_{i=1}^N \mathrm{Var}\big(o_i(t_0)\big) + 2\sum_{r=1}^2 \sum_{i=1}^N \mathrm{Cov}\big(o_i(t_0), o_{i+r}(t_0)\big).
\end{aligned}
\label{eq:truncated_variance}
\end{equation}

Since $o_i(t_0)$ is unitarily equivalent to $-\sigma_i^x$, its spectral norm is invariant, $\|o_i(t_0)\| = \|\sigma_i^x\| = 1$, which implies $\mathrm{Var}(o_i(t_0)) \le 1$. Applying the Cauchy--Schwarz inequality $|\mathrm{Cov}(o_i, o_j)| \le \sqrt{\mathrm{Var}(o_i)\mathrm{Var}(o_j)} \le 1$ to each surviving term in Eq.~\eqref{eq:truncated_variance} yields the universal upper bound $\mathrm{Var}_{|\Psi_{\mathrm{sep}}\rangle}[O(t_0)] \le 5N$. Conversely, choosing the polarized product state $|\Psi_{\mathrm{sep}}\rangle = \left|\uparrow\right\rangle^{\otimes N}$ at $t_0 = 0$ trivially achieves $\mathrm{Var}[O(0)] = N$ (moreover, preparing the transverse product state $|+_y\rangle^{\otimes N}$ at $t_0 = \pi/8$ activates next-nearest-neighbor covariances $\mathrm{Cov}(o_i, o_{i+2}) = \frac{1}{4}\sin^2(4t_0) = \frac{1}{4}$, reaching $\mathrm{Var}[O(\pi/8)] = \frac{3}{2}N$). Sandwiching the maximum variance between these extensive bounds,
\begin{equation}
N \le \max_{|\Psi_{\mathrm{sep}}\rangle,\, t_0} \left\{ \mathrm{Var}_{|\Psi_{\mathrm{sep}}\rangle}\!\left[e^{iH_0 t_0} H_1 e^{-iH_0 t_0}\right] \right\} \le 5N,
\label{eq:sandwich_bound}
\end{equation}
rigorously establishes $\alpha = 1$.

\section{Operator Growth Method to Determine the Scaling Behaviour of the TFIM\label{sec:operator_growth}}
To establish a lower bound on $\alpha$, we evaluate the variance of $e^{iH_\lambda t} H_1 e^{-iH_\lambda t}$ at $t = 0$ on the separable product state $|\Psi_{\rm sep}\rangle = |0\rangle^{\otimes N}$ (where $\sigma_i^z|0\rangle_i = |0\rangle_i$), yielding $\max_{|\Psi_{\rm sep}\rangle, t}\{\text{Var}_{|\Psi_{\rm sep}\rangle}[e^{iH_\lambda t}H_1 e^{-iH_\lambda t}]\} \geq \text{Var}_{|0\rangle^{\otimes N}}[H_1] = \sum_{i=1}^N \text{Var}_{|0\rangle_i}[\sigma_i^x] = N$, which requires $\alpha \geq 1$ in Eq.~(\ref{eq:TFI_alpha_1}).
To upper bound $\alpha$ at arbitrary evolution times $t > 0$, we follow the operator-growth approach of Ref.~\cite{shi2024universal}. 
Expressing the collective generator in terms of local site operators $h_{X_j} = -\sigma_j^x$ supported on $X_j = \{j\}$ gives the two-point connected dynamic correlation expansion
\begin{equation}
\begin{aligned}
\text{Var}_{|\Psi_{\rm sep}\rangle}&\left[e^{iH_\lambda t} H_1 e^{-iH_\lambda t}\right] \\
&= \sum_{j,k=1}^N \text{Cov}_{|\Psi_{\rm sep}\rangle}\left[h_{X_j}^{(H)}(t), h_{X_k}^{(H)}(t)\right],
\label{eq:TFI_cov_sum}
\end{aligned}
\end{equation}
where $\text{Cov}_{|\Psi_{\rm sep}\rangle}[A, B] \equiv \frac{1}{2}\langle\{A, B\}\rangle - \langle A\rangle\langle B\rangle$ and $h_{X_j}^{(H)}(t) \equiv e^{iH_\lambda t} h_{X_j} e^{-iH_\lambda t}$. 
Because $H_\lambda$ contains only nearest-neighbor interactions and $|\Psi_{\rm sep}\rangle$ is separable, the Lieb-Robinson bound constrains spatial correlations outside the effective light cone of velocity $v_{\rm LR}$ according to $\left|\text{Cov}_{|\Psi_{\rm sep}\rangle}[h_{X_j}^{(H)}(t), h_{X_k}^{(H)}(t)]\right| \leq C \exp(-[d(X_j, X_k) - v_{\rm LR}t]/\xi)$, where $C$ and $\xi$ are $N$-independent constants and $d(X_j, X_k)$ denotes the lattice distance~\cite{shi2024universal}. 
Summing over all lattice pairs $(j,k)$ yields $\text{Var}_{|\Psi_{\rm sep}\rangle}[e^{iH_\lambda t}H_1 e^{-iH_\lambda t}] \leq \gamma^2(t) N$, where $\gamma(t)$ is independent of $N$. 
Thus, at any finite evolution time $t$, the variance cannot exceed linear scaling ($\alpha \leq 1$).

Crucially, for the integrable transverse field Ising chain, we can eliminate the exponential time growth of $\gamma(t) \sim e^{v_{\rm LR}t/\xi}$ as $t \to \infty$ by mapping Eq.~\eqref{eq:tfim_hamiltonian} to a free-fermion model via the Jordan-Wigner transformation~\cite{shi2024universal,pfeuty1970one}. 
Although individual spin operators $h_{X_i}^{(H)}(t)$ become nonlocal strings over time, the collective Heisenberg-evolved generator $e^{iH_\lambda t} H_1 e^{-iH_\lambda t}$ remains strictly quadratic in the fermionic creation and annihilation operators $c_i^\dagger, c_i$.
Specifically, it expands into four types of Hermitian two-body fermionic basis operators $\mathcal{O}_{ij}^{(1)} = c_i^\dagger c_j + \text{H.c.}$, $\mathcal{O}_{ij}^{(2)} = c_i c_j^\dagger + \text{H.c.}$, $\mathcal{O}_{ij}^{(3)} = c_i^\dagger c_j^\dagger + \text{H.c.}$, and $\mathcal{O}_{ij}^{(4)} = i(c_i^\dagger c_j^\dagger - \text{H.c.})$ as~\cite{shi2024universal}
\begin{equation}
e^{iH_\lambda t} H_1 e^{-iH_\lambda t} = \sum_{i=1}^N \sum_{j \geq i}^N \sum_{a=1}^4 \eta_{ij}^a(t) \mathcal{O}_{ij}^a = \sum_{i=1}^N \tilde{\mathcal{O}}_i,
\label{eq:fermion_expansion}
\end{equation}
where $\tilde{\mathcal{O}}_i \equiv \frac{1}{2}\sum_{a=1}^4 (\sum_{j \geq i}^N \eta_{ij}^a \mathcal{O}_{ij}^a + \sum_{j \leq i}^N \eta_{ji}^a \mathcal{O}_{ji}^a)$.
In the thermodynamic limit, the exact two-body spreading coefficients $\eta_{ij}^a$ decay exponentially with site separation $j - i$ ($j \geq i$) as $|\eta_{ij}^a| \sim p^{j-i}$, where $p = 1/\lambda$ in the paramagnetic phase ($\lambda > 1$), $p = \lambda$ in the ferromagnetic phase ($\lambda < 1$), and $p = 0$ at the quantum critical point ($\lambda = 1$)~\cite{shi2024universal}. 
This rapid spatial decay guarantees the uniform locality condition for all $t$:
\begin{equation}
\begin{aligned}
\lim_{k \to \infty} \lim_{N \to \infty} \sum_{i \leq k} \sum_{j \geq k} |\eta_{ij}^a| &= \lim_{k \to \infty} \int_1^k dx \int_k^\infty dy \, |\eta_{xy}^a| \\
&\sim \frac{1 - p^{k-1}}{(\ln p)^2} < \infty.
\end{aligned}
\label{eq:locality_condition}
\end{equation}
Equation~\eqref{eq:locality_condition} ensures that each component $\tilde{\mathcal{O}}_i$ acts effectively as a quasi-local operator with finite spatial support across any bipartition cut $k$. 
Because non-overlapping operators have vanishing covariance in any separable state $|\Psi_{\rm sep}\rangle$, the variance of Eq.~\eqref{eq:fermion_expansion} is uniformly bounded by $O(N)$ at all times $t$.

Combining the lower bound ($\alpha \geq 1$) and the uniform free-fermion upper bound ($\alpha \leq 1$) uniquely fixes $\alpha = 1$ in Eq.~\eqref{eq:TFI_alpha_1}.


%

\end{document}